%% file: Paper_revised.tex
\documentclass[conference]{cssconf}

\usepackage{amsmath,amssymb,mathtools}
\usepackage[T1]{fontenc}
\usepackage{cite}
\usepackage{microtype}
\usepackage[nospread,noshrink]{flushend}

\usepackage[hidelinks]{hyperref}
\usepackage{import}
\usepackage{color}

\newtheorem{assumption}{Assumption}
\newtheorem{lemma}{Lemma}
\newtheorem{theorem}{Theorem}
\newtheorem{corollary}{Corollary}

\newtheorem{remark}{Remark}

  \makeatletter
  \def\@begintheorem#1#2{\@IEEEtmpitemindent\itemindent
    \topsep 0.5\baselineskip\@plus 2\p@\@minus 1\p@\partopsep\z@\rmfamily\trivlist%
    \item[\hskip\labelsep{\indent\bfseries #1\ #2:}]\itemindent\@IEEEtmpitemindent\itshape}
  \def\@opargbegintheorem#1#2#3{\@IEEEtmpitemindent\itemindent
    \topsep 0.5\baselineskip\@plus 2\p@\@minus 1\p@\partopsep\z@\rmfamily\trivlist%
    \item[\hskip\labelsep{\indent\bfseries #1\ #2}\ (#3):]\itemindent\@IEEEtmpitemindent\itshape}
  \def\@endtheorem{\endtrivlist}
  \makeatother

\newcommand{\He}{\operatorname{He}}
\newcommand{\Him}{\operatorname{Im}}
\newcommand{\col}{\operatorname{col}}
\newcommand{\diag}{\operatorname{diag}}
\newcommand{\Res}{\operatorname*{Res}}
\newcommand{\RHp}{\mathcal{RH}_{\infty}}
\newcommand{\jj}{\mathrm{j}}
\newcommand{\Ccl}{\overline{\mathbb C}_{+}}

\title{Passivity Certificates for Grid-Forming Networks \\ under Grid-Following Power Support}

\author{
\authorblockN{
Alexander Och\authorrefmark{1},
Verena Häberle\authorrefmark{2},
Jakob Niehues\authorrefmark{3}\authorrefmark{4},
Ada Sterzer\authorrefmark{3}\authorrefmark{4},
Andreas Ulbig\authorrefmark{1}
}
\authorblockA{
\authorrefmark{1}IAEW at RWTH Aachen University, Aachen, Germany\\
\authorrefmark{2}IfA at ETH Zurich, Zurich, Switzerland\\
\authorrefmark{3}Potsdam Institute for Climate Impact Research, Potsdam, Germany\\
\authorrefmark{4}Institut f\"ur Mathematik, Technische Universit\"at Berlin, Berlin, Germany\\
a.och@iaew.rwth-aachen.de
}
}

\begin{document}
\maketitle

\begin{abstract}
Passivity-based stability certificates for grid-forming (GFM) networks typically neglect or treat grid-following (GFL) units as constant power sources. In this work, we quantify how the dynamic response of GFL units at remote buses changes such a certificate at the GFM buses. In a quasi-stationary network model, a stable elimination of the GFL buses gives an exact update of the passivity margin at the GFM ports in frequency and voltage-derivative coordinates. With a baseline certificate for the GFM devices and two steady-state conditions, this update establishes internal feedback stability of the GFM devices with the reduced network. Filtered GFL active-power support adds margin and preserves the certificate for every gain. Lagged GFL reactive-power support consumes margin and, if the baseline certificate holds with zero margin, invalidates the sufficient certificate. On the IEEE nine-bus system, the stability regions of a linearized dynamic-network model increase by up to about 22\% in the active channel and decrease by less than 1\% in the reactive channel. Finite-horizon simulations of a nonlinear electromagnetic-transient model show the same active-channel sign for moderate gains, whereas very large gains reverse it.
\end{abstract}

\section{Introduction}\label{sec:introduction}
Grid-forming (GFM) converters act as voltage sources that set frequency and voltage, whereas grid-following (GFL) units synchronize to the measured grid voltage and inject controlled currents. How these units interact depends on both the network and the device responses \cite{rosso2020,jiang2023}. Passivity-based analysis assesses stability component by component \cite{harnefors2016}.

Decentralized certificates derive network-level stability guarantees from local device conditions. Examples are gain--phase conditions \cite{huang2024}, positive-real bus criteria \cite{pates2019}, local passivity criteria for converter-interfaced generation \cite{dey2023}, small-phase conditions for GFM networks with voltage droop \cite{niehues2026}, and loop-shifted passivity conditions for GFM networks \cite{haeberle2026}. The latter also underlie a proposal for stability-oriented grid codes \cite{haeberle2026nggc}. In \cite[Rem.~5]{haeberle2026}, the power injections of loads do not respond to frequency or voltage. GFL units, however, increasingly provide active-power/frequency (P/f) and reactive-power/voltage (Q/V) support. Because they map frequency or voltage to power, they have the opposite signal causality of the devices in these certificates. For swing-equation models, load-side frequency control is known to preserve stability under passivity-type conditions \cite{zhao2014,kasis2017}. We ask how a specified GFL response changes an available GFM certificate and whether the stability region changes in the same direction. We find that filtered GFL P/f support adds margin to the certificate and, in line with \cite{zhao2014,kasis2017}, preserves it for every gain. Lagged GFL Q/V support instead consumes margin and invalidates the certificate that \cite{haeberle2026} provides for the quasi-stationary network model, because that certificate holds with no margin to spare. Losing this sufficient certificate does not imply instability. In a nine-bus case study, the stability region of a linearized dynamic-network model grows under P/f support, except for fast GFM filters, and shrinks under lagged Q/V support. An EMT model shows the same active-channel trend for moderate gains.

To establish these findings, we build on the quasi-stationary network model of \cite{haeberle2026}, for which a loop-shifted passivity certificate of the GFM network is available, and eliminate the GFL buses by a Schur complement \cite{dorfler2013}. The baseline, i.e., the original system with constant-power GFL units, differs from the system with GFL support only in the dynamic GFL response, so buses, lines, operating point, steady injections, and GFM devices are shared. The key step is an exact, frequency-wise correction of the passivity margin at the GFM ports. Unlike constant matrix-valued passivity indices \cite{ru2026}, it resolves the GFL response at each frequency, and unlike results for passively terminated networks \cite{anderson1973}, it also shows when the certificate is lost. Its sign follows from the imaginary part of the GFL response: a negative imaginary part adds margin, and a positive one consumes it, which explains the opposite effects of P/f and Q/V support. Our main result shows that, under an additional steady-state condition, the updated certificate guarantees internal feedback stability of the GFM devices with the reduced network, also when the GFM dynamics couple active and reactive power.

The analysis is small-signal and concerns only the reduced interconnection. It does not establish stability of the complete unreduced internal-state model and does not cover dynamic lines, detailed inner loops, phase-locked loops (PLLs), delays, unbalance, nonlinear behavior, or coupled GFL $p/q$ dynamics.

\section{Network Model and Baseline Certificate}\label{sec:model}
\subsection{Network and remote response}
We consider a transmission network in which all buses without converters have been eliminated by Kron reduction \cite{dorfler2013}, so that every remaining bus hosts a GFM or a GFL unit. The nonempty sets $\mathcal R$ and $\mathcal L$ denote the GFM and the GFL buses, respectively. Whereas \cite{haeberle2026} considers a network Kron-reduced to its GFM buses, we keep the GFL buses and eliminate them only after including their response in \eqref{eq:YA}. The analysis starts from the quasi-stationary small-signal network model of \cite[Def.~5]{haeberle2026} on $\mathcal R\cup\mathcal L$. The channel separation of this model rests on the small-angle and dominantly inductive approximations of \cite[Sec.~III-A, (13)--(19)]{haeberle2026}, because a common line ratio alone does not remove the $p/q$ coupling of the full power-flow Jacobian. As in \cite[Defs.~4--5]{haeberle2026}, our model neglects shunts, and all exact identities below refer to this approximation. For the fixed operating-point voltage magnitudes $v_i>0$, define the vectors of incremental bus power outputs and angle/normalized-voltage coordinates by
\begin{equation*}
 \begin{aligned}
 \zeta_p&=\Delta\delta,\quad y_p=\Delta p,\quad y_q=\Delta q,\\
 \zeta_q&=\Delta|v|_n=\diag_i(v_i)^{-1}\Delta|v|.
 \end{aligned}
\end{equation*}
With $y=\col(y_p,y_q)$ and $\zeta=\col(\zeta_p,\zeta_q)$, the transmission network model is
\begin{equation}
 y=(N_p\oplus N_q)\zeta.
 \label{eq:level1}
\end{equation}
Here, $X\oplus Y:=\diag(X,Y)$ denotes the block-diagonal direct sum. For effective susceptances $b_{ij}=b_{ji}\geq0$ and the network's uniform resistance-to-reactance ratio $\rho\geq0$, put $w_{ij}=b_{ij}v_iv_j/(1+\rho^2)$. The entries are
\begin{align}
 (N_p)_{ij}&=(N_q)_{ij}=-w_{ij},\quad i\ne j,\notag\\
 (N_p)_{ii}&=\sum_{j\ne i}w_{ij}, \notag \\
 (N_q)_{ii}&=\sum_{j\ne i}
 \frac{b_{ij}(2v_i^2-v_iv_j)}{1+\rho^2}.
 \label{eq:level1-entries}
\end{align}
For $\kappa\in\{p,q\}$, partition $N_\kappa$ into $rr$, $r\ell$, $\ell r$, and
$\ell\ell$ blocks, with $N_{\kappa,r\ell}=N_{\kappa,\ell r}^{\top}$, and split $\zeta_{\kappa}$ and $y_{\kappa}$ accordingly.
\begin{equation}
\begin{bmatrix}
y_{r,\kappa}\\
y_{\ell,\kappa}
\end{bmatrix}
=
\underbrace{
\begin{bmatrix}
N_{\kappa,rr}&N_{\kappa,r\ell}\\
N_{\kappa,\ell r}&N_{\kappa,\ell\ell}
\end{bmatrix}}_{N_\kappa}
\begin{bmatrix}
\zeta_{r,\kappa}\\
\zeta_{\ell,\kappa}
\end{bmatrix}.
\label{eq:partition}
\end{equation}

The GFL buses satisfy
\begin{equation}
 \begin{split}
 y_{\ell,\kappa}&=A_{\ell,\kappa}(s)\zeta_{\ell,\kappa},\\
 0&=N_{\kappa,\ell r}\zeta_{r,\kappa}
 +(N_{\kappa,\ell\ell}-A_{\ell,\kappa})\zeta_{\ell,\kappa},
 \end{split}
 \label{eq:remote-balance}
\end{equation}
where the first equation, the remote response $A_{\ell,\kappa}$, is the incremental power response of the GFL units and the second equation is the power balance at the GFL buses, so their angles and voltages follow from those at the GFM buses. We write $\RHp$ for real-rational proper maps without poles in the closed right half-plane (RHP), $\Ccl=\{s:\operatorname{Re}s\geq0\}$, and $\He X=(X+X^*)/2$. The Hermitian imaginary part $\Him X=(X-X^*)/(2\jj)$ is the entrywise imaginary part for symmetric $X$.
\begin{assumption}[Network and remote model]\label{ass:network}\label{ass:remote}
The graph in \eqref{eq:level1-entries} is connected and $N_{q,\ell\ell}$ is nonsingular. Each $A_{\ell,\kappa}\in\RHp$ has a symmetric steady-state gain $A_{\ell,\kappa}(0)$.
\end{assumption}

Connectivity implies $N_{p,\ell\ell}\succ0$. For the reactive block $N_{q,\ell\ell}$, only nonsingularity is assumed, and positive definiteness is imposed where needed.

The baseline sets $A_{\ell,\kappa}\equiv0$ in \eqref{eq:remote-balance}, so the incremental power of the GFL units is zero. Define
\begin{align}
 N_{r,\kappa}^{\mathrm b}
 &:=N_{\kappa,rr}-N_{\kappa,r\ell}N_{\kappa,\ell\ell}^{-1}N_{\kappa,\ell r},
 \label{eq:Y0p}\\
 E_\kappa&:=(N_{\kappa,\ell\ell}-A_{\ell,\kappa})^{-1},\notag\\
 N_{r,\kappa}^{A}
 &:=N_{\kappa,rr}-N_{\kappa,r\ell}E_\kappa N_{\kappa,\ell r}.
 \label{eq:YA}
\end{align}
Eliminating $\zeta_{\ell,\kappa}$ from \eqref{eq:remote-balance} gives $y_{r,\kappa}=N_{r,\kappa}^{A}\zeta_{r,\kappa}$. Thus, $N_{r,\kappa}^{\mathrm b}$ and $N_{r,\kappa}^{A}$ describe the network seen from the GFM buses without and with GFL support. The active complement $L_r:=N_{r,p}^{\mathrm b}$ is a connected weighted Laplacian \cite{dorfler2013}, so that
\begin{equation}
 L_r=L_r^\top\succeq0,\qquad
 \ker L_r=\operatorname{span}\{\mathbf1\}.
 \label{eq:LA}
\end{equation}
Stacking both channels gives $y_r=\col(y_{r,p},y_{r,q})$, $\zeta_r=\col(\zeta_{r,p},\zeta_{r,q})$, and $N_r^\sigma=N_{r,p}^\sigma\oplus N_{r,q}^\sigma$ for $\sigma\in\{\mathrm b,A\}$. The maps $\mathcal N_{r,\kappa}^\sigma=N_{r,\kappa}^\sigma/s$ and $\mathcal N_r^\sigma=N_r^\sigma/s$ express the network in the angle and normalized voltage derivatives $s\zeta_r$ of \cite{haeberle2026}. We call ports in these coordinates derivative ports.

\subsection{Baseline certificate}
For a block-diagonal loop shift $\Gamma_r=\Gamma_{r,p}\oplus\Gamma_{r,q}$, set
\begin{equation}
 (\mathcal N_r^\sigma)^\Gamma=\mathcal N_r^\sigma+\Gamma_r.
 \label{eq:shifted-network}
\end{equation}
Let $\mathcal D_r$ map the negative power injections of the GFM devices to the derivative outputs $s\zeta_r$. We use passivity as defined in \cite[Defs.~2--3]{haeberle2026}. A proper real-rational map is passive if it has no open-RHP poles, a nonnegative Hermitian part on the imaginary axis wherever it is finite, and only simple imaginary-axis poles with Hermitian positive-semidefinite residues. Strict passivity requires open-LHP poles and a positive-definite Hermitian part at all finite frequencies, including $\omega=0$.

\begin{assumption}[Baseline certificate]\label{ass:baseline}\label{ass:retained}
\emph{(a)} The map $(\mathcal N_r^{\mathrm b})^\Gamma$ is passive. The proper shift $\Gamma_r$ has open-LHP poles except possibly a simple origin pole, and $\Gamma_r(\jj\infty)=0$.

\emph{(b)} The retained map $\mathcal D_r$ is proper and
\begin{equation}
 \mathcal D_r^\Gamma
 :=\mathcal D_r(I-\Gamma_r\mathcal D_r)^{-1}
 \label{eq:DRgamma}
\end{equation}
is well posed and strictly passive.
\end{assumption}

The certificate applies a loop shift and device conditions of \cite{haeberle2026} to the baseline \eqref{eq:Y0p}. Unlike the decoupled droop devices there, but as the node models in \cite{niehues2026}, $\mathcal D_r$ may have coupled $p/q$ dynamics.

The network and device requirements constrain the shift jointly. Consider a scalar voltage droop $\mathcal D_{q,0}=d/(1+\tau s)$ with derivative-port map $\mathcal D_q=s\mathcal D_{q,0}/v$. For $\Gamma_q=g/s$ and $d,\tau,v,g>0$,
\begin{equation*}
 \mathcal D_q^\Gamma(s)=\frac{sd/v}{\tau s+1-gd/v}.
\end{equation*}
If $1-gd/v>0$, this map is stable but vanishes at $s=0$ and is therefore not strictly passive. For $gd/v=1$, that is, when the shift matches the inverse voltage droop, the origin factor cancels, leaving $d/(v\tau)>0$ as in \cite[extended version, App.~C, (64)--(66)]{haeberle2026}. The shifted reactive power in \cite{niehues2026} rests on the same matching. A proper derivative-port map also requires strictly proper physical voltage-output rows.

The baseline \eqref{eq:Y0p} eliminates the GFL buses as constant-power buses, so the reduced network stays invariant to a uniform angle shift, see \eqref{eq:LA}. It generally differs from an electrical reduction with zero incremental remote current, such as a Kron reduction, since nonzero steady currents couple incremental current and power. A certificate obtained for a different reference network therefore does not carry over automatically. For symmetric static networks, the shifted Hermitian part at $\omega\neq0$ depends only on $\Gamma_r$ (Section~\ref{sec:margin}), so a certificate obtained with the same shift transfers to \eqref{eq:Y0p} if and only if $N_{r,\kappa}^{\mathrm b}+\Res_{s=0}\Gamma_{r,\kappa}\succeq0$.

\section{Remote Elimination and Passivity Margin}\label{sec:margin}
\subsection{Stable elimination}
The remote response is admissible for reduction when its elimination has a stable proper inverse.
\begin{lemma}[Stable remote elimination]\label{lem:elimination}
Under Assumption~\ref{ass:network}, for each channel,
\begin{equation}
 \begin{aligned}
 E_\kappa\in\RHp\ \Longleftrightarrow\quad&
 \det(N_{\kappa,\ell\ell}-A_{\ell,\kappa}(s))\ne0,\\
 &\forall s\in\Ccl\cup\{\infty\}.
 \end{aligned}
 \label{eq:det-condition}
\end{equation}
Then $N_{r,\kappa}^{A}\in\RHp$. A sufficient condition is
\begin{equation}
 N_{\kappa,\ell\ell}\succ0,\qquad -A_{\ell,\kappa}\text{ passive}.
 \label{eq:coercive-screen}
\end{equation}
\end{lemma}

Criterion \eqref{eq:det-condition} is exact, and \eqref{eq:coercive-screen} is a sufficient screen. Neither implies retained-network passivity (proof in Appendix~\ref{app:elimination}).

\subsection{Exact margin update}
For a stable elimination of the GFL buses, define the baseline margin, its correction, and the origin residue with GFL support by
\begin{align}
 M_\kappa^{\mathrm b}(\omega)
 &:=\He\bigl((\mathcal N_{r,\kappa}^{\mathrm b})^\Gamma(\jj\omega)\bigr),\notag\\
 \Delta M_\kappa(\omega)
 &:=\He\!\left(\frac{N_{r,\kappa}^{A}(\jj\omega)-N_{r,\kappa}^{\mathrm b}}
 {\jj\omega}\right),\notag\\
 R_\kappa^A&:=N_{r,\kappa}^{A}(0)+\Res_{s=0}\Gamma_{r,\kappa}.
 \label{eq:residue}
\end{align}
Both shifted networks carry the same loop shift $\Gamma_r$, so it cancels in $\Delta M_\kappa$.
\begin{theorem}[Exact margin and passivity]\label{thm:margin}
Let Assumptions~\ref{ass:network} and~\ref{ass:baseline}(a) hold, and let
\eqref{eq:det-condition} hold for channel $\kappa$. For every $\omega>0$,
\begin{align}
 \Delta M_\kappa(\omega)
 &=-\frac1\omega N_{\kappa,r\ell}E_\kappa(\jj\omega)
   \Him\bigl(A_{\ell,\kappa}(\jj\omega)\bigr)\notag\\
 &\hspace{12mm}\times E_\kappa(\jj\omega)^*N_{\kappa,\ell r}.
 \label{eq:margin}
\end{align}
The map $(\mathcal N_{r,\kappa}^A)^\Gamma$ is proper, vanishes as $s\to\infty$, and has no closed-RHP pole except possibly a simple origin pole with Hermitian residue $R_\kappa^A$. It is passive if and only if
\begin{equation}
 \begin{aligned}
 M_\kappa^{\mathrm b}(\omega)+\Delta M_\kappa(\omega)&\succeq0
 \quad\forall\omega>0,\\
 R_\kappa^A&\succeq0.
 \end{aligned}
 \label{eq:checklist}
\end{equation}
\end{theorem}

A negative-semidefinite Hermitian imaginary part of the remote response $A_{\ell,\kappa}$ adds margin, whereas a positive-semidefinite one consumes it. For any angle or voltage deviation pattern $z$ across the GFM buses and $\eta=E_\kappa(\jj\omega)^*N_{\kappa,\ell r}z$,
\begin{equation*}
 z^*\Delta M_\kappa(\omega)z
 =-\frac1\omega\eta^*\Him\bigl(A_{\ell,\kappa}(\jj\omega)\bigr)\eta.
\end{equation*}
The map from $z$ to $\eta$ thus determines which remote responses are visible in each retained direction, and some directions may receive no correction. Its sign does not imply monotonicity in the controller gain, because $E_\kappa$ also depends on that gain.

Symmetry of the static baseline gives $M_\kappa^{\mathrm b}(\omega)=\He\Gamma_{r,\kappa}(\jj\omega)$ for $\omega>0$. As for frequency-dependent passivity indices \cite{bao2007}, a nonzero baseline margin at finite frequencies is therefore a property of the chosen shift and a compatible device certificate. It vanishes for the quasi-stationary shift of Section~\ref{sec:specializations}, so there any margin consumption violates \eqref{eq:checklist}. A positive baseline margin can absorb a negative correction, while the origin residue is checked separately (proof in Appendix~\ref{app:margin}).

\section{Internal Stability at the GFM Ports}\label{sec:physical}

Let $r=|\mathcal R|$ and $V_r=\diag_{i\in\mathcal R}v_i$. The physical GFM device map $\mathcal D_{r,0}$ and the reduced network form the negative-feedback loop
\begin{equation}
 \begin{aligned}
 \col(\Delta\omega_r,\Delta|v|_r)&=\mathcal D_{r,0}(w_{\mathrm D}-y_r),\\
 y_r&=\mathcal N_r^A(s\zeta_r+w_{\mathrm N}),
 \end{aligned}
 \label{eq:device-sign}
\end{equation}
with disturbances $w_{\mathrm D}$ at the device input and $w_{\mathrm N}$ at the network input. Physical and derivative ports are related by
\begin{align}
 S_r&=I_r\oplus sV_r^{-1},\qquad \mathcal D_r=S_r\mathcal D_{r,0},
 \label{eq:port-coordinates}\\
 \mathcal N_{r,0}^{A}&=\mathcal N_r^A S_r
 =\frac{N_{r,p}^{A}}s\oplus N_{r,q}^{A}V_r^{-1}.
 \label{eq:physical-network}
\end{align}

\begin{figure}[tb!]
	\begin{small}
	\begin{center}
		\def\svgwidth{\columnwidth}
		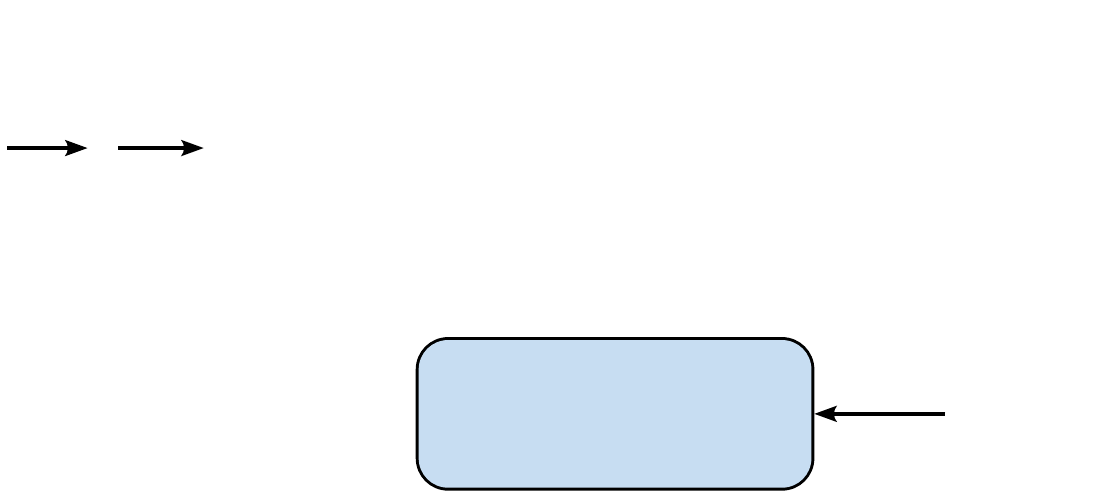
		\caption{Negative-feedback loop of the GFM devices and the reduced network. The
		physical ports carry $\col(\Delta\omega_r,\Delta|v|_r)$, and the derivative ports
		carry $s\zeta_r$.}
		\label{fig:loop}
	\end{center}
	\end{small}
\end{figure}

Thus the subscript $0$ denotes physical ports, while evaluation of a transfer function at $s=0$ gives its steady-state gain. The loop depicted in Fig.~\ref{fig:loop} maps $\col(w_{\mathrm D},w_{\mathrm N})$ to $\col(s\zeta_r,y_r)$ through the four closed-loop blocks \cite[Def.~1]{haeberle2026}
\begin{equation}
 \mathcal D_r\#\mathcal N_r^A=
  \begin{bmatrix}\Phi_r&-\Phi_r\mathcal N_r^A\\
 \mathcal N_r^A\Phi_r&\mathcal N_r^A (I-\Phi_r\mathcal N_r^A)\end{bmatrix},
 \label{eq:four-block}
\end{equation}
where the upper-left block, from $w_{\mathrm D}$ to $s\zeta_r$, is
\begin{equation}
 \Phi_r:=(I+\mathcal D_r\mathcal N_r^A)^{-1}\mathcal D_r.
 \label{eq:TR}
\end{equation}
Internal stability means that all four blocks belong to $\RHp$. The same construction defines $\#$ for the loop-shifted pair in Lemma~\ref{thm:main} and for the physical pair $(\mathcal D_{r,0},\mathcal N_{r,0}^A)$ in Theorem~\ref{prop:physical-closure}.
\begin{lemma}[Retained-port composition]\label{thm:main}
Let Assumptions~\ref{ass:network}--\ref{ass:baseline} hold. If
\eqref{eq:det-condition} and \eqref{eq:checklist} hold for both channels, then
\begin{equation}
 \mathcal D_r^\Gamma\#(\mathcal N_r^A)^\Gamma\in\RHp,
 \qquad \Phi_r\in\RHp.
 \label{eq:shifted-closure}
\end{equation}
\end{lemma}

\begin{proof}
Theorem~\ref{thm:margin} makes the channel direct sum
$(\mathcal N_r^A)^\Gamma$ passive. Its zero feedthrough ensures the
high-frequency condition of \cite[Thm.~1]{haeberle2026}, which gives the
first conclusion. The loop-shift identity
\begin{equation}
 \Phi_r=\bigl(I+\mathcal D_r^\Gamma(\mathcal N_r^A)^\Gamma\bigr)^{-1}
 \mathcal D_r^\Gamma
 \label{eq:shift-identity}
\end{equation}
gives the second.
\end{proof}

Of the four blocks in \eqref{eq:four-block}, only $\Phi_r$ is invariant under the loop shift \cite[Sec.~II-C]{haeberle2026}. Its physical counterpart, defined in \eqref{eq:Phi}, equals $S_r^{-1}\Phi_r$ (Appendix~\ref{app:physical}) and thus integrates the voltage-derivative output, which can create an origin pole even if $\Phi_r\in\RHp$. Under a steady-state kernel condition, the next theorem, our main result, shows that this pole cancels and that all four physical blocks are stable. On the derivative-port side, it assumes only $\Phi_r\in\RHp$.

\begin{theorem}[Internal stability of GFM network]\label{prop:physical-closure} 
Suppose $\Phi_r\in\RHp$ and $N_r^A\in\RHp$, with $N_{r,p}^A(0)=L_r$ as in \eqref{eq:LA}. Let $\mathcal D_{r,0}\in\RHp$ have nonsingular steady-state gain, put $\widetilde V=I_r\oplus V_r^{-1}$, and define
\begin{align}
 &J(0):=(0_r\oplus I_r)+\widetilde V\mathcal D_{r,0}(0)(L_r\oplus N_{r,q}^A(0)).
 \label{eq:J0}\\
 \text{If}\quad&\ker J(0)=\operatorname{span}\{(\mathbf1;0)\},
 \label{eq:DCR}\\
 \text{then}\quad
 &\Phi_{r,0}:=(I+\mathcal D_{r,0}\mathcal N_{r,0}^{A})^{-1}\mathcal D_{r,0}\in\RHp,
 \label{eq:Phi}\\
 &\mathcal D_{r,0}\#\mathcal N_{r,0}^{A}\in\RHp.
 \label{eq:closure}
\end{align}
\end{theorem}

In the remote model, $A_{\ell,p}(0)=0$ ensures $N_{r,p}^A(0)=L_r$. Without disturbances, the steady-state equations of the loop \eqref{eq:device-sign} are $J(0)\zeta_r=0$. The kernel condition \eqref{eq:DCR} thus only requires the linearized steady state to be unique up to the uniform angle shift permitted by rotational invariance, an inherent property of power networks as power flows only depend on angle differences. Any further null direction would require a special degeneracy of the network and device steady-state equations. Together with Lemma~\ref{thm:main}, the theorem establishes internal feedback stability of the GFM devices with the reduced network (proof in Appendix~\ref{app:physical}).

For instance, if only the steady-state gain of the devices is block diagonal, $\mathcal D_{r,0}(0)=D_p\oplus D_q$ with positive diagonal $D_p,D_q$, then \eqref{eq:DCR} reduces to nonsingularity of $N_{r,q}^A(0)+C_q^{-1}$ with $C_q=V_r^{-1}D_q$, which holds if $N_{r,q}^A(0)+C_q^{-1}\succ0$.

\section{Active and Reactive Responses}\label{sec:specializations}
The active GFL response acts on the frequency $\Delta\omega_\ell=s\Delta\delta_\ell$, whereas the reactive response acts on the voltage $\Delta|v|_{n,\ell}$ itself. At the derivative ports, only the reactive response thus contains an integrator. This difference produces the opposite margin effects on the certificate.

\subsection{Filtered active-power response}
\begin{corollary}[Active margin addition]\label{prop:active}
Under Assumptions~\ref{ass:network}--\ref{ass:baseline}, set $A_{\ell,q}=0$ and
\begin{equation}
 A_{\ell,p}(s)=-\diag_{i\in\mathcal L}\frac{k_{p,i}}{\omega_0}\frac{s}{1+\tau_{\ell,p,i}s},
 \label{eq:active-map}
\end{equation}
with $k_{p,i},\tau_{\ell,p,i}>0$ and the nominal angular frequency $\omega_0$. Then $E_p\in\RHp$, $N_{r,p}^A(0)=N_{r,p}^{\mathrm b}$, and
\begin{align}
 W_p(\omega)&:=\diag_i\frac{k_{p,i}/\omega_0}{1+\omega^2\tau_{\ell,p,i}^2},\notag\\
 \Delta M_p(\omega)&=N_{p,r\ell}E_p(\jj\omega)W_p(\omega)\notag\\
 &\quad\times E_p(\jj\omega)^*N_{p,\ell r}\succeq0.
 \label{eq:active-margin}
\end{align}
If the device hypotheses and \eqref{eq:DCR} of
Theorem~\ref{prop:physical-closure} hold at $A_\ell=0$, then
\eqref{eq:closure} holds for all finite gains $k_{p,i}>0$ in
\eqref{eq:active-map}.
\end{corollary}

\begin{proof}
The scalar map $s/(1+\tau_{\ell,p,i}s)$ is positive real for $\tau_{\ell,p,i}>0$. Hence
$-A_{\ell,p}$ is passive, and $N_{p,\ell\ell}\succ0$ gives stable elimination by
Lemma~\ref{lem:elimination}. Since
$\Him A_{\ell,p}(\jj\omega)=-\omega W_p(\omega)$,
Theorem~\ref{thm:margin} gives \eqref{eq:active-margin}.
Since $A_{\ell,p}(0)=0$ and $A_{\ell,q}=0$, the residues and $J(0)$ are unchanged.
Lemma~\ref{thm:main} and Theorem~\ref{prop:physical-closure} apply.
\end{proof}
In frequency coordinates,
\begin{equation*}
 \Delta p_i=-\frac{k_{p,i}}{1+\tau_{\ell,p,i}s}\frac{\Delta\omega_i}{\omega_0},
\end{equation*}
so \eqref{eq:active-map} is the common filtered P/f droop of GFL units with per-unit gain $k_{p,i}$. The conclusion for unrestricted
finite gains is specific to the stated model. The added margin is
finite-frequency slack for further active-channel corrections. Owing to
channel separation, it cannot offset reactive losses.

\subsection{Reactive-power/voltage response}
\begin{corollary}[Reactive margin consumption]\label{prop:reactive}
Let Assumptions~\ref{ass:network} and~\ref{ass:baseline}(a) hold,
$N_{q,\ell\ell}\succ0$, and
\begin{equation}
 A_{\ell,q}(s)=-\diag_{i\in\mathcal L}\frac{k_{q,i}}{1+\tau_{\ell,q,i}s},
 \label{eq:reactive-map}
\end{equation}
with per-unit gains $k_{q,i}>0$ and lags $\tau_{\ell,q,i}>0$. Then $E_q\in\RHp$, and
\begin{align}
 W_\tau(\omega)&:=\diag_i\frac{k_{q,i}\tau_{\ell,q,i}}{1+\omega^2\tau_{\ell,q,i}^2},\notag\\
 \Delta M_q(\omega)&=-N_{q,r\ell}E_q(\jj\omega)W_\tau(\omega)\notag\\ 
 &\quad\times E_q(\jj\omega)^*N_{q,\ell r}\preceq0,
 \label{eq:reactive-consumption}\\
 N_{r,q}^A(0)&-N_{r,q}^{\mathrm b}\succeq0.
 \label{eq:reactive-residue}
\end{align}
If $M_q^{\mathrm b}(\omega)=0$, the first inequality in \eqref{eq:checklist} fails precisely when the lag is visible at the retained ports, i.e.,
\begin{equation}
 N_{q,r\ell}E_q(\jj\omega)W_\tau(\omega)^{1/2}\ne0.
 \label{eq:visibility}
\end{equation}
This holds at every $\omega>0$.
\end{corollary}

\begin{proof}
The scalar map $(1+\tau_{\ell,q,i}s)^{-1}$ is positive real for $\tau_{\ell,q,i}>0$, so
Lemma~\ref{lem:elimination} gives stable elimination. Substituting
$\Him A_{\ell,q}(\jj\omega)=\omega W_\tau(\omega)$ into
\eqref{eq:margin} gives \eqref{eq:reactive-consumption}. With
$K_q=\diag_i k_{q,i}$,
\begin{align*}
 N_{r,q}^A(0)-N_{r,q}^{\mathrm b}
 &=N_{q,r\ell}\bigl[N_{q,\ell\ell}^{-1}-(N_{q,\ell\ell}+K_q)^{-1}\bigr]\\
 &\hspace{8mm}\times N_{q,\ell r}\succeq0,
\end{align*}
by inverse monotonicity on positive-definite matrices. The margin loss is
$BB^*$ for $B=N_{q,r\ell}E_qW_\tau^{1/2}$, proving the visibility criterion.
Since $\tau_{\ell,q,i}>0$, both $W_\tau\succ0$ and $E_q$ are invertible. Connectivity gives $N_{q,r\ell}\ne0$, hence $B\ne0$.
\end{proof}

The quasi-stationary shift of \cite[extended version, App.~C, (61)]{haeberle2026}
is $\Gamma_{r,p}=0$, $\Gamma_{r,q}=G_{r,q}/s$ with positive diagonal $G_{r,q}$,
so the baseline margin in Theorem~\ref{thm:margin} is
\begin{equation}
 M_p^{\mathrm b}(\omega)=M_q^{\mathrm b}(\omega)=0,
 \qquad\omega>0.
 \label{eq:zero-budget}
\end{equation}
If the baseline certificate holds, visible reactive lag therefore invalidates this \emph{sufficient} certificate, which does not imply instability. Conversely, by Theorem~\ref{thm:margin}, a shift keeps the finite-frequency condition in \eqref{eq:checklist} under the lag precisely when $\He\Gamma_{r,q}(\jj\omega)\succeq-\Delta M_q(\omega)$ for all $\omega>0$, with $\Delta M_q$ from \eqref{eq:reactive-consumption}.  Whether frequency-dependent multipliers \cite{gorbunov2026} can encode this requirement while the device certificate remains valid is open. Static reactive response is finite-frequency neutral but changes the network in steady-state and hence the steady-state kernel condition in Theorem~\ref{prop:physical-closure}.

\begin{remark}[Port dependence]\label{rem:ports}
The sign in Corollary~\ref{prop:reactive} is specific to the derivative ports of the baseline certificate \cite{haeberle2026}. At the voltage ports $\zeta_{r,q}$, the response \eqref{eq:reactive-map} does not reduce the network's Hermitian part, since $\He E_q\preceq N_{q,\ell\ell}^{-1}$. However, as certificate conditions depend on the chosen ports \cite{cifelli2026}, transferring the certificate would require a separate proof.
\end{remark}

\section{Case Study}\label{sec:case}
Sections~\ref{sec:margin}--\ref{sec:specializations} describe how remote GFL responses change a passivity-based stability certificate as in \cite{haeberle2026}, not the stability boundary. We therefore distinguish the \emph{certificate region}, in which such a certificate holds, from the \emph{stability region} of the investigated model. For the model in which the certificate is derived, the former is a conservative subset of the latter. In this study, the quasi-stationary certificate imposes no bound on the GFM P/f droop gain $d_p$ \cite[Cor.~1]{haeberle2026} and persists for every $k_p$ (Corollary~\ref{prop:active}), whereas every $k_q>0$ invalidates it (Corollary~\ref{prop:reactive}). The quasi-stationary model thus has no finite active-channel boundary. We therefore test whether the stability regions of a linearized dynamic-network model and a nonlinear electromagnetic-transient (EMT) model change with the same signs as the underlying derivative-port corrections, that is, grow under P/f support and shrink under reactive lag. Both contain dynamics that our analysis neglects, so the quasi-stationary certificate, which admits every $d_p$, is not contained in their stability regions and does not predict them quantitatively.

\begin{figure}[tb!]
	\begin{small}
	\begin{center}
		\def\svgwidth{0.92\columnwidth}
		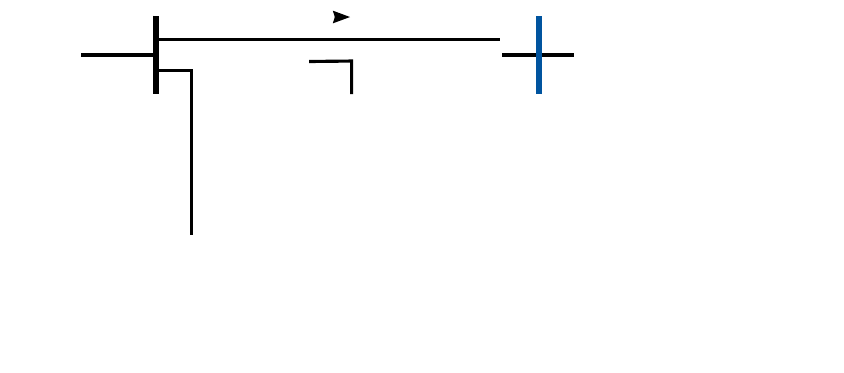
		\caption{IEEE nine-bus system with GFM and GFL placement. Transformers are not shown. The label marks the bus of the EMT load step.}
		\label{fig:9bus}
	\end{center}
	\end{small}
\end{figure}
Both models use the IEEE nine-bus system in Fig.~\ref{fig:9bus} ($\omega_0=2\pi\cdot50$\,rad/s, 100-MVA base, uniform $\rho=0.16$) with three homogeneous GFMs replacing the generators at the buses $i\in\mathcal R$ and three homogeneous GFLs at the load buses $i\in\mathcal L$. The GFMs use filtered droop control \cite[(22)]{haeberle2026},
\begin{equation}
 \mathcal D_{r,0}(s)=\frac{d_p}{1+\tau_ps}I_3\oplus\frac{d_q}{1+\tau_qs}I_3,
 \label{eq:case-gfm}
\end{equation}
with droop gains $d_p$ [rad/s] and $d_q$ [p.u.] and filter time constants $\tau_p$ and $\tau_q$. In the active-power study, the GFLs follow \eqref{eq:active-map} with $A_{\ell,q}=0$, and in the reactive-power study \eqref{eq:reactive-map} with $A_{\ell,p}=0$, in both cases with uniform gains $k_\kappa\in\{0,10,31.42,100,314.2\}$ and lags $\tau_{\ell,\kappa,i}=0.1$\,s. Since converter and system base coincide, these gains correspond to P/f and relative Q/V droops $1/k_\kappa$ from 10\% to 0.32\%. The P/f droops of 10\% and 3.2\% lie within the 2--12\% range of European grid codes \cite{rfg2016}, whereas the gains $100$ and $314.2$ are stress tests.

The dynamic-network model linearizes this system exactly, including line dynamics, at zero steady GFL injection and uses \eqref{eq:case-gfm} with the ideal maps \eqref{eq:active-map} and \eqref{eq:reactive-map}. It represents each GFM transformer by its series reactance, connects the GFLs directly to the high-voltage (HV) buses, and contains no loads or shunts. The EMT model keeps the HV lines and adds bus shunts, constant-impedance loads, the detailed two-stage GFM transformers, and the GFL transformers. Its average-value converters use cascaded PI control, cf.~\cite[Sec.~3.3]{winkens}. The GFMs realize \eqref{eq:case-gfm} through inner voltage and current loops. Each GFL computes the power reference of \eqref{eq:active-map} from its PLL frequency and tracks it through a slow power loop, with a time constant of about 2.5\,s, at a nonzero setpoint. Hence, \eqref{eq:active-map} holds only nominally. Unlike in \cite{winkens}, the controllers are continuous-time except for the PLL phase integrator and one-sample measurement delays, and no virtual inductance is used.

The active-power study varies $(\tau_p,d_p)$ at $d_q=0.1$ and $\tau_q=0.1$\,s, and the reactive-power study varies $(\tau_q,d_q)$ at $d_p=4$\,rad/s and $\tau_p=0.1$\,s. For each $\tau_\kappa$, bisection along $d_\kappa$ locates $d_{\kappa,\mathrm{crit}}$, assuming a single stable-to-unstable transition. In the dynamic-network model, $d_{\kappa,\mathrm{crit}}$ is the smallest $d_\kappa$ with an eigenvalue in the closed right half-plane, and the single transition is confirmed in all slices. In the EMT model, a 0.1-p.u.\ constant-impedance load step at the marked bus in Fig.~\ref{fig:9bus} follows initialization and GFL activation. Each simulation scenario covers up to 500\,s with a fixed step of $10^{-4}$\,s. A simulation scenario counts as unstable if it fails numerically, or if the oscillation amplitude of the converter frequencies and active powers more than doubles relative to a post-disturbance reference window or keeps growing by more than about 5\%. Bisection resolves each EMT boundary to about 0.1\%, but the boundary also inherits the uncertainty of this finite-horizon classification. Both models are compared through the relative shift $\varepsilon_\kappa=d_{\kappa,\mathrm{crit}}(\tau_\kappa,k_\kappa)/d_{\kappa,\mathrm{crit}}(\tau_\kappa,0)-1$, in percent, of each boundary from the baseline without GFL support, $k_\kappa=0$, at the same $\tau_\kappa$ and otherwise identical parameters. Positive $\varepsilon_\kappa$ indicates an enlarged stability region.

\begin{figure}[tb!]
	\begin{small}
	\begin{center}
		\def\svgwidth{\columnwidth}
		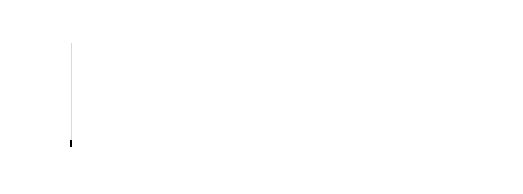
		\caption{$\lambda_{\min}(\Delta M_p(\omega))$ (left) and
	$-\lambda_{\min}(\Delta M_q(\omega))$ (right) for the nonzero gains of
	Figs.~\ref{fig:case-pf-dyn}--\ref{fig:case-pf-emt}.}
		\label{fig:dM}
	\end{center}
	\end{small}
\end{figure}

Fig.~\ref{fig:dM} evaluates the correction of Theorem~\ref{thm:margin} for the quasi-stationary reduction of the dynamic-network model at its operating point. With zero baseline margin \eqref{eq:zero-budget}, the finite-frequency condition in \eqref{eq:checklist} holds at $\omega$ if and only if $\lambda_{\min}(\Delta M_\kappa(\omega))\geq0$, and $\Delta M_\kappa\equiv0$ at zero gain. This eigenvalue is positive in the active and negative in the reactive channel. In both channels, it is nearly constant at low frequencies and decays at high frequencies. The active correction acts mainly below $1/\tau_{\ell,p,i}=10$\,rad/s and grows with the gain at all shown frequencies. The reactive band widens with the gain, and the reactive curves reverse their order between low and high frequencies.

\begin{figure}[tb!]
	\begin{small}
	\begin{center}
		\def\svgwidth{\columnwidth}
		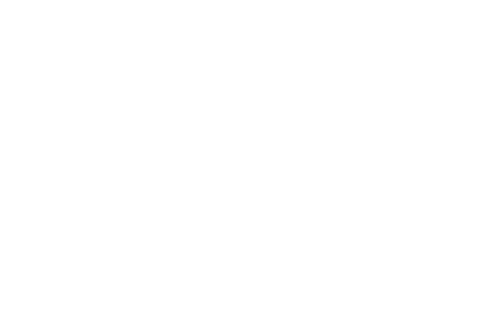
		\caption{Linearized dynamic-network model, active channel: boundary $d_{p,\mathrm{crit}}$ (left) and relative shift $\varepsilon_p$ from baseline $k_p=0$ (right) versus $\tau_p$. Shaded: certificate region of \cite{haeberle2026} for the baseline.}
		\label{fig:case-pf-dyn}
	\end{center}
	\end{small}
\end{figure}

In the dynamic-network model (Fig.~\ref{fig:case-pf-dyn}), the shaded region shows the original dynamic-network certificate \cite[Thm.~2]{haeberle2026} at zero GFL gain, which we do not extend to nonzero gains or to the EMT model. Its boundary at $d_p=4.39$\,rad/s lies an order of magnitude or more below the stability boundary. For $\tau_p\gtrsim0.05$\,s, every gain enlarges the stability region, consistent with the sign of the correction in Corollary~\ref{prop:active}. The enlargement grows with the gain and reaches about 22\% at $\tau_p=1$\,s. As $\tau_p$ increases from 0.01 to 1\,s, the critical mode moves from about 230 to 32\,rad/s, toward the band of the correction. At the mode frequency, the correction grows with the gain (Fig.~\ref{fig:dM}). For $\tau_p\lesssim0.05$\,s, the mode lies above 130\,rad/s, the correction is even smaller, and the region contracts slightly, by at most about 1\%.

\begin{figure}[tb!]
	\begin{small}
	\begin{center}
		\def\svgwidth{\columnwidth}
		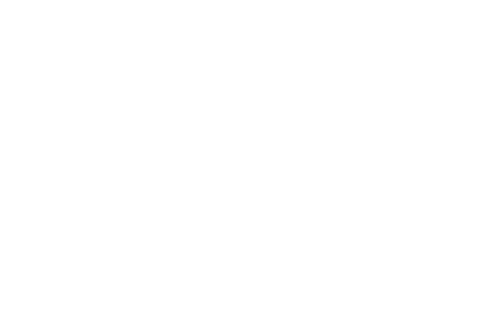
		\caption{Linearized dynamic-network model, reactive channel: boundary $d_{q,\mathrm{crit}}$ (left) and relative shift $\varepsilon_q$ from baseline $k_q=0$ (right) versus $\tau_q$.}
		\label{fig:case-qv-dyn}
	\end{center}
	\end{small}
\end{figure}

In the reactive channel (Fig.~\ref{fig:case-qv-dyn}), the zero baseline margin \eqref{eq:zero-budget} and Corollary~\ref{prop:reactive} invalidate the quasi-stationary certificate for every $k_q>0$. The stability region contracts at every $\tau_q$ and gain, but only by about 0.04\% for $k_q=10$ and by less than 1\% overall. The sign of the derivative-port correction carries over, whereas the binary loss of the certificate does not. Near the critical mode at 320\,rad/s, the consumption grows with the gain, as does the contraction for $\tau_q\gtrsim0.012$\,s. In the dynamic-network model, which adds line dynamics to the quasi-stationary model, the stability region thus changes with the signs of the derivative-port corrections in both channels, except for fast GFM filters in the active channel. The reactive effect is comparable to the EMT bisection resolution, whereas the active effect clearly exceeds it. The EMT study therefore addresses only the active channel, without reactive support and for $\tau_p\geq0.1$\,s.

\begin{figure}[tb!]
	\begin{small}
	\begin{center}
		\def\svgwidth{\columnwidth}
		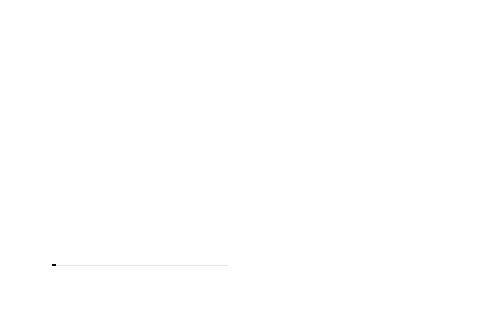
		\caption{EMT model, active channel: boundary estimate $d_{p,\mathrm{crit}}$ (left) and relative shift $\varepsilon_p$ from baseline $k_p=0$ (right) versus $\tau_p$.}
		\label{fig:case-pf-emt}
	\end{center}
	\end{small}
\end{figure}

In the EMT model (Fig.~\ref{fig:case-pf-emt}), the baseline boundary is about a third of the dynamic-network boundary. The two models differ in control, network, nonlinearity, operating point, and stability criterion. For $k_p\leq100$, GFL support enlarges the estimated stability region by about 1--4\% at all investigated time constants, with the same sign as in the dynamic-network model. The enlargement saturates, and the gains are not clearly ordered. This agreement is a model-specific observation and does not test Corollary~\ref{prop:active}. For $k_p=314.2$, the region contracts from $\tau_p\approx0.3$\,s on, by about 20\% at $\tau_p=1$\,s, where the linearized dynamic-network model shows an enlargement of similar size. The unrestricted-gain conclusion of Corollary~\ref{prop:active} should thus not be extrapolated to realized controllers.

\begin{figure}[tb!]
	\begin{small}
	\begin{center}
		\def\svgwidth{\columnwidth}
		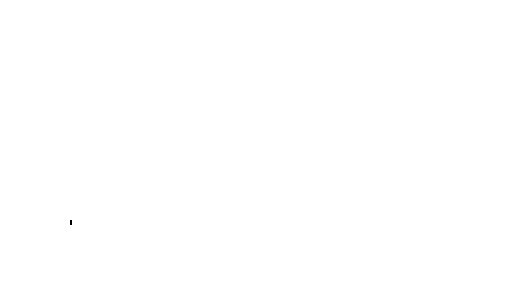
		\caption{Droop-frequency deviation (left) and filter-capacitor voltage magnitude (right) of GFM~2 for $\tau_p=0.5$\,s, $d_p=52$\,rad/s, and $k_p\in\{0,10,100,314.2\}$ (20-ms moving averages).}
		\label{fig:emt-raw}
	\end{center}
	\end{small}
\end{figure}

Fig.~\ref{fig:emt-raw} illustrates the classification at a point between the baseline and the moderate-gain boundaries of Fig.~\ref{fig:case-pf-emt}. Without support, the oscillation at about 27.7\,rad/s grows almost threefold and then persists at a nearly constant amplitude. The scenario thus meets the doubling criterion and counts as unstable, although it remains bounded. With $k_p=10$ and 100, the oscillations decay, whereas the scenario with $k_p=314.2$ diverges numerically within about 30\,s, with intermittent dc-side current limiting.

\section{Conclusion}\label{sec:conclusion}
Stable elimination of remote GFL responses permits an exact update of the passivity margin at the GFM ports. At the derivative ports of \cite{haeberle2026}, the Hermitian imaginary part of the remote response determines its finite-frequency effect, and the steady-state behavior enters through a separate residue condition. With a baseline shifted-device certificate and the steady-state kernel condition, these results guarantee internal feedback stability of the GFM devices with the reduced network. Filtered P/f support preserves the certificate for every gain. Lagged Q/V support consumes derivative-port margin even when its steady-state contribution is favorable. Whether a certificate tolerates reactive GFL support therefore depends on its ports and on its baseline margin. Restoring the certificate under lagged reactive support requires a loop shift whose baseline margin covers the consumption~\eqref{eq:reactive-consumption}. Constructing such shifts is left for future work.

In the nine-bus study, the stability regions of a linearized dynamic-network model and, for moderate active-power gains, of an EMT model changed with the same signs as the derivative-port corrections of the nominal maps, but their size was not predicted. Fast GFM filters and very large gains of realized controllers limit this correspondence. This evidence is qualitative and model-specific, with finite horizons in the EMT case. It neither extends the certificate beyond its quasi-stationary model nor identifies a mechanism.

\useRomanappendicesfalse
\appendices
\section{Elimination and Margin Identity}
\subsection{Proof of Lemma~\ref{lem:elimination}}\label{app:elimination}
\begin{proof}
The matrix $N_{\kappa,\ell\ell}-A_{\ell,\kappa}$ is proper and analytic on $\Ccl$. Nonvanishing determinant there and at infinity gives a proper stable inverse by the adjugate formula. Conversely, evaluating the product of the matrix and its analytic inverse gives nonsingularity, also at infinity. Equation~\eqref{eq:YA} then gives $N_{r,\kappa}^A\in\RHp$. 

Under \eqref{eq:coercive-screen}, positive realness of $-A_{\ell,\kappa}$
extends its nonnegative Hermitian part to $\Ccl$ and infinity. This follows
by the minimum principle applied to
$\operatorname{Re}(x^*(-A_{\ell,\kappa}(s))x)$ for fixed $x$, using stability
and properness at the boundary. Hence
$\He(N_{\kappa,\ell\ell}-A_{\ell,\kappa}(s))\succeq N_{\kappa,\ell\ell}\succ0$
there, which gives nonsingularity.
\end{proof}

\subsection{Proof of Theorem~\ref{thm:margin}}\label{app:margin}
\begin{proof}
Let $\Delta N_{r,\kappa}=N_{r,\kappa}^A-N_{r,\kappa}^{\mathrm b}$.
At $s=\jj\omega$, the difference of the Schur complements and the inverse identity give
\begin{align}
 \Delta N_{r,\kappa}
 &=-N_{\kappa,r\ell}(E_\kappa-N_{\kappa,\ell\ell}^{-1})N_{\kappa,\ell r},\notag\\
 E_\kappa-E_\kappa^*
 &=E_\kappa(A_{\ell,\kappa}-A_{\ell,\kappa}^*)E_\kappa^*.
 \label{eq:margin-proof}
\end{align}
Since $N_{\kappa,\ell\ell}^{-1}$ is real symmetric, taking
$\He(\Delta N_{r,\kappa}/(\jj\omega))$ proves \eqref{eq:margin}.

Lemma~\ref{lem:elimination} gives $N_{r,\kappa}^A\in\RHp$.
Assumption~\ref{ass:baseline}(a) therefore implies that
$(\mathcal N_{r,\kappa}^A)^\Gamma$ is proper, vanishes as $s\to\infty$, and
has only a possible simple origin pole, with residue $R_\kappa^A$.
Symmetry of $A_{\ell,\kappa}(0)$ makes $N_{r,\kappa}^A(0)$ symmetric;
the baseline's Hermitian residue likewise makes
$\Res_{s=0}\Gamma_{r,\kappa}$ Hermitian. The Hermitian part at positive
frequencies is $M_\kappa^{\mathrm b}+\Delta M_\kappa$; real rationality
supplies the negative-frequency condition. At a removable origin,
continuity supplies the condition at $\omega=0$. Thus the definition of passivity
reduces exactly to \eqref{eq:checklist}.
\end{proof}

\section{Proof of Theorem~\ref{prop:physical-closure}}\label{app:physical}
\begin{proof}
\emph{Coordinate recovery.} Define the matrix analytic near zero
\begin{equation}
 J(s)=\diag(sI_r,I_r)+\widetilde V\mathcal D_{r,0}(s)N_r^A(s).
 \label{eq:J}
\end{equation}
Its value at $s=0$ is \eqref{eq:J0}. Since
$\diag(sI_r,I_r)S_r=s\widetilde V$, rational matrix identities yield
\begin{align}
 \Phi_r&=sJ^{-1}\widetilde V\mathcal D_{r,0},
 \label{eq:JTR}\\
 \Phi_{r,0}&=S_r^{-1}\Phi_r
 =\diag(sI_r,V_r)J^{-1}\widetilde V\mathcal D_{r,0}.
 \label{eq:JPhi}
\end{align}
The second identity follows also from
$(I+S_r\mathcal D_{r,0}\mathcal N_r^A)S_r
=S_r(I+\mathcal D_{r,0}\mathcal N_r^AS_r)$ and identifies
$\Phi_{r,0}$ with \eqref{eq:Phi}.

Nonsingularity of $\mathcal D_{r,0}(0)$ gives a local analytic inverse.
By \eqref{eq:JTR} and $\Phi_r\in\RHp$, the matrix $sJ^{-1}$ is analytic
at zero, so $J^{-1}=R_J/s+J_{\rm an}$. The residue equation
$J(0)R_J=0$ and \eqref{eq:DCR} give
$R_J=(\mathbf1;0)c^\top$. Multiplication by
$\diag(sI_r,V_r)$ therefore removes this pole in \eqref{eq:JPhi}.
Away from zero, $S_r^{-1}\Phi_r$ is analytic on $\Ccl$ and proper at
infinity. Hence $\Phi_{r,0}\in\RHp$. 

\emph{Four-block closure.} Abbreviate $D=\mathcal D_{r,0}$,
$N=\mathcal N_{r,0}^A$, $\Phi=\Phi_{r,0}$, and $Q=(I+DN)^{-1}$. Then
\begin{equation}
 Q=I-\Phi N,\qquad
 D\#N=\begin{bmatrix}\Phi&Q-I\\N\Phi&NQ\end{bmatrix}.
 \label{eq:physical-blocks}
\end{equation}
The physical network $N$ is proper and has no closed-RHP pole except
possibly at zero, by \eqref{eq:physical-network}. Thus all displayed blocks
are proper and analytic away from zero. Near zero, use the local inverse
of $D$ to write
\begin{equation}
 \begin{split}
 Q&=\Phi D^{-1},\qquad NQ=D^{-1}(I-Q),\\
 N\Phi&=D^{-1}(I-Q)D.
 \end{split}
 \label{eq:local-closure}
\end{equation}
All right-hand sides are analytic there, so every physical feedback block
is stable without a globally stable inverse of $D$.
\end{proof}

\end{document}

%% file: fig/blockdiag.pdf_tex
\begingroup%
  \makeatletter%
  \providecommand\color[2][]{%
    \errmessage{(Inkscape) Color is used for the text in Inkscape, but the package 'color.sty' is not loaded}%
    \renewcommand\color[2][]{}%
  }%
  \providecommand\transparent[1]{%
    \errmessage{(Inkscape) Transparency is used (non-zero) for the text in Inkscape, but the package 'transparent.sty' is not loaded}%
    \renewcommand\transparent[1]{}%
  }%
  \providecommand\rotatebox[2]{#2}%
  \newcommand*\fsize{\dimexpr\f@size pt\relax}%
  \newcommand*\lineheight[1]{\fontsize{\fsize}{#1\fsize}\selectfont}%
  \ifx\svgwidth\undefined%
    \setlength{\unitlength}{535.9324634bp}%
    \ifx\svgscale\undefined%
      \relax%
    \else%
      \setlength{\unitlength}{\unitlength * \real{\svgscale}}%
    \fi%
  \else%
    \setlength{\unitlength}{\svgwidth}%
  \fi%
  \global\let\svgwidth\undefined%
  \global\let\svgscale\undefined%
  \makeatother%
  \begin{picture}(1,0.44958056)%
    \lineheight{1}%
    \setlength\tabcolsep{0pt}%
    \put(0,0){\includegraphics[width=\unitlength,page=1]{blockdiag.pdf}}%
    \put(0.42530806,0.06190018){\color[rgb]{0,0,0}\makebox(0,0)[lt]{\lineheight{0}\smash{\begin{tabular}[t]{l}{\large $\mathcal N_r^A = \frac{1}{s} N_r^A$}\end{tabular}}}}%
    \put(0,0){\includegraphics[width=\unitlength,page=2]{blockdiag.pdf}}%
    \put(0.22241625,0.30096051){\color[rgb]{0,0,0}\makebox(0,0)[lt]{\lineheight{0}\smash{\begin{tabular}[t]{l}{\large $\mathcal D_{r,0}$}\end{tabular}}}}%
    \put(0,0){\includegraphics[width=\unitlength,page=3]{blockdiag.pdf}}%
    \put(0.60929038,0.30096051){\color[rgb]{0,0,0}\makebox(0,0)[lt]{\lineheight{0}\smash{\begin{tabular}[t]{l}{\large $S_r$}\end{tabular}}}}%
    \put(0,0){\includegraphics[width=\unitlength,page=4]{blockdiag.pdf}}%
    \put(0.12417713,0.12348891){\color[rgb]{0,0,0}\makebox(0,0)[lt]{\lineheight{0}\smash{\begin{tabular}[t]{l}$y_r = \begin{bmatrix}\\\Delta p_{r}\\[3pt]\\\Delta q_{r}\\\end{bmatrix}$\end{tabular}}}}%
    \put(0.36924882,0.37071769){\color[rgb]{0,0,0}\makebox(0,0)[lt]{\lineheight{0}\smash{\begin{tabular}[t]{l}$\begin{bmatrix}\\\Delta \omega_{r}\\[3pt]\\\Delta |v|_r\\\end{bmatrix}$\end{tabular}}}}%
    \put(0.72346543,0.37071769){\color[rgb]{0,0,0}\makebox(0,0)[lt]{\lineheight{0}\smash{\begin{tabular}[t]{l}$s \zeta_r = \begin{bmatrix}\\\Delta \omega_{r}\\[3pt]\\s \Delta |v|_{n,r}\\\end{bmatrix}$\end{tabular}}}}%
    \put(0.00563329,0.33816349){\color[rgb]{0,0,0}\makebox(0,0)[lt]{\lineheight{0}\smash{\begin{tabular}[t]{l}$w_\mathrm{D}$\end{tabular}}}}%
    \put(0.93871707,0.09629694){\color[rgb]{0,0,0}\makebox(0,0)[lt]{\lineheight{0}\smash{\begin{tabular}[t]{l}$w_\mathrm{N}$\end{tabular}}}}%
    \put(0.11469649,0.28304544){\color[rgb]{0,0,0}\makebox(0,0)[lt]{\lineheight{0}\smash{\begin{tabular}[t]{l}-\end{tabular}}}}%
    \put(0.88208331,0.09405623){\color[rgb]{0,0,0}\makebox(0,0)[lt]{\lineheight{0}\smash{\begin{tabular}[t]{l}+\end{tabular}}}}%
    \put(0,0){\includegraphics[width=\unitlength,page=5]{blockdiag.pdf}}%
  \end{picture}%
\endgroup%

%% file: fig/9busnew.pdf_tex
\begingroup%
  \makeatletter%
  \providecommand\color[2][]{%
    \errmessage{(Inkscape) Color is used for the text in Inkscape, but the package 'color.sty' is not loaded}%
    \renewcommand\color[2][]{}%
  }%
  \providecommand\transparent[1]{%
    \errmessage{(Inkscape) Transparency is used (non-zero) for the text in Inkscape, but the package 'transparent.sty' is not loaded}%
    \renewcommand\transparent[1]{}%
  }%
  \providecommand\rotatebox[2]{#2}%
  \newcommand*\fsize{\dimexpr\f@size pt\relax}%
  \newcommand*\lineheight[1]{\fontsize{\fsize}{#1\fsize}\selectfont}%
  \ifx\svgwidth\undefined%
    \setlength{\unitlength}{404.20065308bp}%
    \ifx\svgscale\undefined%
      \relax%
    \else%
      \setlength{\unitlength}{\unitlength * \real{\svgscale}}%
    \fi%
  \else%
    \setlength{\unitlength}{\svgwidth}%
  \fi%
  \global\let\svgwidth\undefined%
  \global\let\svgscale\undefined%
  \makeatother%
  \begin{picture}(1,0.44077242)%
    \lineheight{1}%
    \setlength\tabcolsep{0pt}%
    \put(0,0){\includegraphics[width=\unitlength,page=1]{9busnew.pdf}}%
    \put(-0.00136457,0.28462235){\color[rgb]{0,0,0}\makebox(0,0)[lt]{\lineheight{1.25}\smash{\begin{tabular}[t]{l}GFM 1\end{tabular}}}}%
    \put(0,0){\includegraphics[width=\unitlength,page=2]{9busnew.pdf}}%
    \put(0.66710367,0.28462235){\color[rgb]{0,0,0}\makebox(0,0)[lt]{\lineheight{1.25}\smash{\begin{tabular}[t]{l}GFM 2\end{tabular}}}}%
    \put(0.45848744,0.03261478){\color[rgb]{0,0,0}\makebox(0,0)[lt]{\lineheight{1.25}\smash{\begin{tabular}[t]{l}GFM 3\end{tabular}}}}%
    \put(0.62214261,0.08463509){\color[rgb]{0,0,0}\makebox(0,0)[lt]{\lineheight{1.25}\smash{\begin{tabular}[t]{l}GFL 2\end{tabular}}}}%
    \put(0.05199993,0.08463509){\color[rgb]{0,0,0}\makebox(0,0)[lt]{\lineheight{1.25}\smash{\begin{tabular}[t]{l}GFL 3\end{tabular}}}}%
    \put(0.37036428,0.20324141){\color[rgb]{0,0,0}\makebox(0,0)[lt]{\lineheight{1.25}\smash{\begin{tabular}[t]{l}GFL 1\end{tabular}}}}%
    \put(0.56307495,0.22588766){\color[rgb]{0,0,0}\makebox(0,0)[lt]{\lineheight{1.25}\smash{\begin{tabular}[t]{l}Load Step\end{tabular}}}}%
    \put(0,0){\includegraphics[width=\unitlength,page=3]{9busnew.pdf}}%
    \put(0.8517233,0.3129692){\color[rgb]{0,0,0}\makebox(0,0)[lt]{\lineheight{1.25}\smash{\begin{tabular}[t]{l}{\footnotesize GFM bus}\\{\footnotesize $i \in \mathcal{R}$}\end{tabular}}}}%
    \put(0,0){\includegraphics[width=\unitlength,page=4]{9busnew.pdf}}%
    \put(0.8517233,0.19805494){\color[rgb]{0,0,0}\makebox(0,0)[lt]{\lineheight{1.25}\smash{\begin{tabular}[t]{l}{\footnotesize GFL bus}\\{\footnotesize $i \in \mathcal{L}$}\end{tabular}}}}%
    \put(0,0){\includegraphics[width=\unitlength,page=5]{9busnew.pdf}}%
  \end{picture}%
\endgroup%

%% file: fig/dM_lambda.pdf_tex
\begingroup%
  \makeatletter%
  \providecommand\color[2][]{%
    \errmessage{(Inkscape) Color is used for the text in Inkscape, but the package 'color.sty' is not loaded}%
    \renewcommand\color[2][]{}%
  }%
  \providecommand\transparent[1]{%
    \errmessage{(Inkscape) Transparency is used (non-zero) for the text in Inkscape, but the package 'transparent.sty' is not loaded}%
    \renewcommand\transparent[1]{}%
  }%
  \providecommand\rotatebox[2]{#2}%
  \newcommand*\fsize{\dimexpr\f@size pt\relax}%
  \newcommand*\lineheight[1]{\fontsize{\fsize}{#1\fsize}\selectfont}%
  \ifx\svgwidth\undefined%
    \setlength{\unitlength}{250.03857422bp}%
    \ifx\svgscale\undefined%
      \relax%
    \else%
      \setlength{\unitlength}{\unitlength * \real{\svgscale}}%
    \fi%
  \else%
    \setlength{\unitlength}{\svgwidth}%
  \fi%
  \global\let\svgwidth\undefined%
  \global\let\svgscale\undefined%
  \makeatother%
  \begin{picture}(1,0.36853765)%
    \lineheight{1}%
    \setlength\tabcolsep{0pt}%
    \put(0,0){\includegraphics[width=\unitlength,page=1]{dM_lambda.pdf}}%
    \put(0.13565339,0.05270121){\makebox(0,0)[t]{\lineheight{1.25}\smash{\begin{tabular}[t]{c}0.1\end{tabular}}}}%
    \put(0,0){\includegraphics[width=\unitlength,page=2]{dM_lambda.pdf}}%
    \put(0.21616096,0.05270121){\makebox(0,0)[t]{\lineheight{1.25}\smash{\begin{tabular}[t]{c}1\end{tabular}}}}%
    \put(0,0){\includegraphics[width=\unitlength,page=3]{dM_lambda.pdf}}%
    \put(0.29666854,0.05270121){\makebox(0,0)[t]{\lineheight{1.25}\smash{\begin{tabular}[t]{c}10\end{tabular}}}}%
    \put(0,0){\includegraphics[width=\unitlength,page=4]{dM_lambda.pdf}}%
    \put(0.3771761,0.05270121){\makebox(0,0)[t]{\lineheight{1.25}\smash{\begin{tabular}[t]{c}100\end{tabular}}}}%
    \put(0,0){\includegraphics[width=\unitlength,page=5]{dM_lambda.pdf}}%
    \put(0.4576837,0.05270121){\makebox(0,0)[t]{\lineheight{1.25}\smash{\begin{tabular}[t]{c}1000\end{tabular}}}}%
    \put(0.48370089,0.00733322){\makebox(0,0)[lt]{\lineheight{1.25}\smash{\begin{tabular}[t]{l}$\omega \mathrm{[\frac{rad}{s}]}$\end{tabular}}}}%
    \put(0,0){\includegraphics[width=\unitlength,page=6]{dM_lambda.pdf}}%
    \put(0.06266465,0.13773453){\makebox(0,0)[lt]{\lineheight{1.25}\smash{\begin{tabular}[t]{l}$10^{\text{-}6}$\end{tabular}}}}%
    \put(0,0){\includegraphics[width=\unitlength,page=7]{dM_lambda.pdf}}%
    \put(0.06266465,0.19828021){\makebox(0,0)[lt]{\lineheight{1.25}\smash{\begin{tabular}[t]{l}$10^{\text{-}4}$\end{tabular}}}}%
    \put(0,0){\includegraphics[width=\unitlength,page=8]{dM_lambda.pdf}}%
    \put(0.06266465,0.26011069){\makebox(0,0)[lt]{\lineheight{1.25}\smash{\begin{tabular}[t]{l}$10^{\text{-}2}$\end{tabular}}}}%
    \put(0.0370686,0.09663604){\rotatebox{90}{\makebox(0,0)[lt]{\lineheight{1.25}\smash{\begin{tabular}[t]{l}$\lambda_\mathrm{min}(\Delta M_p)$\end{tabular}}}}}%
    \put(0,0){\includegraphics[width=\unitlength,page=9]{dM_lambda.pdf}}%
    \put(0.64277511,0.05270121){\makebox(0,0)[t]{\lineheight{1.25}\smash{\begin{tabular}[t]{c}0.1\end{tabular}}}}%
    \put(0,0){\includegraphics[width=\unitlength,page=10]{dM_lambda.pdf}}%
    \put(0.7232827,0.05270121){\makebox(0,0)[t]{\lineheight{1.25}\smash{\begin{tabular}[t]{c}1\end{tabular}}}}%
    \put(0,0){\includegraphics[width=\unitlength,page=11]{dM_lambda.pdf}}%
    \put(0.8037903,0.05270121){\makebox(0,0)[t]{\lineheight{1.25}\smash{\begin{tabular}[t]{c}10\end{tabular}}}}%
    \put(0,0){\includegraphics[width=\unitlength,page=12]{dM_lambda.pdf}}%
    \put(0.8842979,0.05270121){\makebox(0,0)[t]{\lineheight{1.25}\smash{\begin{tabular}[t]{c}100\end{tabular}}}}%
    \put(0,0){\includegraphics[width=\unitlength,page=13]{dM_lambda.pdf}}%
    \put(0.96480544,0.05270121){\makebox(0,0)[t]{\lineheight{1.25}\smash{\begin{tabular}[t]{c}1000\end{tabular}}}}%
    \put(0,0){\includegraphics[width=\unitlength,page=14]{dM_lambda.pdf}}%
    \put(0.5697864,0.10384663){\makebox(0,0)[lt]{\lineheight{1.25}\smash{\begin{tabular}[t]{l}$10^{\text{-}4}$\end{tabular}}}}%
    \put(0,0){\includegraphics[width=\unitlength,page=15]{dM_lambda.pdf}}%
    \put(0.5697864,0.20593281){\makebox(0,0)[lt]{\lineheight{1.25}\smash{\begin{tabular}[t]{l}$10^{\text{-}2}$\end{tabular}}}}%
    \put(0,0){\includegraphics[width=\unitlength,page=16]{dM_lambda.pdf}}%
    \put(0.54419035,0.09063697){\rotatebox{90}{\makebox(0,0)[lt]{\lineheight{1.25}\smash{\begin{tabular}[t]{l}-$\lambda_\mathrm{min}(\Delta M_q)$\end{tabular}}}}}%
    \put(0,0){\includegraphics[width=\unitlength,page=17]{dM_lambda.pdf}}%
    \put(0.07612578,0.32187972){\makebox(0,0)[lt]{\lineheight{1.25}\smash{\begin{tabular}[t]{l}$k_\kappa = 10$\end{tabular}}}}%
    \put(0,0){\includegraphics[width=\unitlength,page=18]{dM_lambda.pdf}}%
    \put(0.29663367,0.32187972){\makebox(0,0)[lt]{\lineheight{1.25}\smash{\begin{tabular}[t]{l}$k_\kappa= 31.42$\end{tabular}}}}%
    \put(0,0){\includegraphics[width=\unitlength,page=19]{dM_lambda.pdf}}%
    \put(0.56317473,0.32187972){\makebox(0,0)[lt]{\lineheight{1.25}\smash{\begin{tabular}[t]{l}$k_\kappa= 100$\end{tabular}}}}%
    \put(0,0){\includegraphics[width=\unitlength,page=20]{dM_lambda.pdf}}%
    \put(0.79387331,0.32187972){\makebox(0,0)[lt]{\lineheight{1.25}\smash{\begin{tabular}[t]{l}$k_\kappa= 314.2$\end{tabular}}}}%
    \put(0,0){\includegraphics[width=\unitlength,page=21]{dM_lambda.pdf}}%
  \end{picture}%
\endgroup%

%% file: fig/vqa_pf.pdf_tex
\begingroup%
  \makeatletter%
  \providecommand\color[2][]{%
    \errmessage{(Inkscape) Color is used for the text in Inkscape, but the package 'color.sty' is not loaded}%
    \renewcommand\color[2][]{}%
  }%
  \providecommand\transparent[1]{%
    \errmessage{(Inkscape) Transparency is used (non-zero) for the text in Inkscape, but the package 'transparent.sty' is not loaded}%
    \renewcommand\transparent[1]{}%
  }%
  \providecommand\rotatebox[2]{#2}%
  \newcommand*\fsize{\dimexpr\f@size pt\relax}%
  \newcommand*\lineheight[1]{\fontsize{\fsize}{#1\fsize}\selectfont}%
  \ifx\svgwidth\undefined%
    \setlength{\unitlength}{232.5330658bp}%
    \ifx\svgscale\undefined%
      \relax%
    \else%
      \setlength{\unitlength}{\unitlength * \real{\svgscale}}%
    \fi%
  \else%
    \setlength{\unitlength}{\svgwidth}%
  \fi%
  \global\let\svgwidth\undefined%
  \global\let\svgscale\undefined%
  \makeatother%
  \begin{picture}(1,0.65305772)%
    \lineheight{1}%
    \setlength\tabcolsep{0pt}%
    \put(0,0){\includegraphics[width=\unitlength,page=1]{vqa_pf.pdf}}%
    \put(0.0325202,0.18776249){\rotatebox{90}{\makebox(0,0)[lt]{\lineheight{1.25}\smash{\begin{tabular}[t]{l}Boundary $d_p \mathrm{[\frac{rad}{s}]}$\end{tabular}}}}}%
    \put(0.40985157,0.01319648){\makebox(0,0)[lt]{\lineheight{1.25}\smash{\begin{tabular}[t]{l}Time constant $\tau_p$ [s]\end{tabular}}}}%
    \put(0,0){\includegraphics[width=\unitlength,page=2]{vqa_pf.pdf}}%
    \put(0.57616917,0.60528568){\makebox(0,0)[lt]{\lineheight{1.25}\smash{\begin{tabular}[t]{l}Baseline\end{tabular}}}}%
    \put(0,0){\includegraphics[width=\unitlength,page=3]{vqa_pf.pdf}}%
    \put(0.1140215,0.60877825){\makebox(0,0)[lt]{\lineheight{1.25}\smash{\begin{tabular}[t]{l}Certificate Boundary \cite{haeberle2026}\end{tabular}}}}%
    \put(0,0){\includegraphics[width=\unitlength,page=4]{vqa_pf.pdf}}%
    \put(0.79393952,0.60878767){\makebox(0,0)[lt]{\lineheight{1.25}\smash{\begin{tabular}[t]{l}$k_p = 10$\end{tabular}}}}%
    \put(0,0){\includegraphics[width=\unitlength,page=5]{vqa_pf.pdf}}%
    \put(0.07901246,0.56401143){\makebox(0,0)[lt]{\lineheight{1.25}\smash{\begin{tabular}[t]{l}$k_p = 31.42$\end{tabular}}}}%
    \put(0,0){\includegraphics[width=\unitlength,page=6]{vqa_pf.pdf}}%
    \put(0.46542242,0.56401143){\makebox(0,0)[lt]{\lineheight{1.25}\smash{\begin{tabular}[t]{l}$k_p = 100$\end{tabular}}}}%
    \put(0,0){\includegraphics[width=\unitlength,page=7]{vqa_pf.pdf}}%
    \put(0.79393952,0.56401143){\makebox(0,0)[lt]{\lineheight{1.25}\smash{\begin{tabular}[t]{l}$k_p = 314.2$\end{tabular}}}}%
    \put(0,0){\includegraphics[width=\unitlength,page=8]{vqa_pf.pdf}}%
    \put(0.54300241,0.31410939){\rotatebox{90}{\makebox(0,0)[t]{\lineheight{1.25}\smash{\begin{tabular}[t]{c}Relative shift $\varepsilon_p$ [\%]\end{tabular}}}}}%
    \put(0,0){\includegraphics[width=\unitlength,page=9]{vqa_pf.pdf}}%
    \put(0.63019051,0.05867963){\makebox(0,0)[t]{\lineheight{1.25}\smash{\begin{tabular}[t]{c}0.01\end{tabular}}}}%
    \put(0,0){\includegraphics[width=\unitlength,page=10]{vqa_pf.pdf}}%
    \put(0.80590769,0.05867963){\makebox(0,0)[t]{\lineheight{1.25}\smash{\begin{tabular}[t]{c}0.1\end{tabular}}}}%
    \put(0,0){\includegraphics[width=\unitlength,page=11]{vqa_pf.pdf}}%
    \put(0.98162484,0.05867963){\makebox(0,0)[t]{\lineheight{1.25}\smash{\begin{tabular}[t]{c}1\end{tabular}}}}%
    \put(0,0){\includegraphics[width=\unitlength,page=12]{vqa_pf.pdf}}%
    \put(0.61067508,0.13675927){\makebox(0,0)[rt]{\lineheight{1.25}\smash{\begin{tabular}[t]{r}0\end{tabular}}}}%
    \put(0,0){\includegraphics[width=\unitlength,page=13]{vqa_pf.pdf}}%
    \put(0.61067508,0.2857517){\makebox(0,0)[rt]{\lineheight{1.25}\smash{\begin{tabular}[t]{r}10\end{tabular}}}}%
    \put(0,0){\includegraphics[width=\unitlength,page=14]{vqa_pf.pdf}}%
    \put(0.61067508,0.43474414){\makebox(0,0)[rt]{\lineheight{1.25}\smash{\begin{tabular}[t]{r}20\end{tabular}}}}%
    \put(0,0){\includegraphics[width=\unitlength,page=15]{vqa_pf.pdf}}%
    \put(0.13972514,0.05926329){\makebox(0,0)[t]{\lineheight{1.25}\smash{\begin{tabular}[t]{c}0.01\end{tabular}}}}%
    \put(0,0){\includegraphics[width=\unitlength,page=16]{vqa_pf.pdf}}%
    \put(0.31229005,0.05926329){\makebox(0,0)[t]{\lineheight{1.25}\smash{\begin{tabular}[t]{c}0.1\end{tabular}}}}%
    \put(0,0){\includegraphics[width=\unitlength,page=17]{vqa_pf.pdf}}%
    \put(0.48485494,0.05926329){\makebox(0,0)[t]{\lineheight{1.25}\smash{\begin{tabular}[t]{c}1\end{tabular}}}}%
    \put(0,0){\includegraphics[width=\unitlength,page=18]{vqa_pf.pdf}}%
    \put(0.12055979,0.09264517){\makebox(0,0)[rt]{\lineheight{1.25}\smash{\begin{tabular}[t]{r}0\end{tabular}}}}%
    \put(0,0){\includegraphics[width=\unitlength,page=19]{vqa_pf.pdf}}%
    \put(0.12055979,0.20078487){\makebox(0,0)[rt]{\lineheight{1.25}\smash{\begin{tabular}[t]{r}50\end{tabular}}}}%
    \put(0,0){\includegraphics[width=\unitlength,page=20]{vqa_pf.pdf}}%
    \put(0.12055979,0.30892451){\makebox(0,0)[rt]{\lineheight{1.25}\smash{\begin{tabular}[t]{r}100\end{tabular}}}}%
    \put(0,0){\includegraphics[width=\unitlength,page=21]{vqa_pf.pdf}}%
    \put(0.12055979,0.41706419){\makebox(0,0)[rt]{\lineheight{1.25}\smash{\begin{tabular}[t]{r}150\end{tabular}}}}%
    \put(0,0){\includegraphics[width=\unitlength,page=22]{vqa_pf.pdf}}%
  \end{picture}%
\endgroup%

%% file: fig/vqa_qu.pdf_tex
\begingroup%
  \makeatletter%
  \providecommand\color[2][]{%
    \errmessage{(Inkscape) Color is used for the text in Inkscape, but the package 'color.sty' is not loaded}%
    \renewcommand\color[2][]{}%
  }%
  \providecommand\transparent[1]{%
    \errmessage{(Inkscape) Transparency is used (non-zero) for the text in Inkscape, but the package 'transparent.sty' is not loaded}%
    \renewcommand\transparent[1]{}%
  }%
  \providecommand\rotatebox[2]{#2}%
  \newcommand*\fsize{\dimexpr\f@size pt\relax}%
  \newcommand*\lineheight[1]{\fontsize{\fsize}{#1\fsize}\selectfont}%
  \ifx\svgwidth\undefined%
    \setlength{\unitlength}{232.5330658bp}%
    \ifx\svgscale\undefined%
      \relax%
    \else%
      \setlength{\unitlength}{\unitlength * \real{\svgscale}}%
    \fi%
  \else%
    \setlength{\unitlength}{\svgwidth}%
  \fi%
  \global\let\svgwidth\undefined%
  \global\let\svgscale\undefined%
  \makeatother%
  \begin{picture}(1,0.65305772)%
    \lineheight{1}%
    \setlength\tabcolsep{0pt}%
    \put(0,0){\includegraphics[width=\unitlength,page=1]{vqa_qu.pdf}}%
    \put(0.03252018,0.1684104){\rotatebox{90}{\makebox(0,0)[lt]{\lineheight{1.25}\smash{\begin{tabular}[t]{l}Boundary $d_q$ [pu]\end{tabular}}}}}%
    \put(0.54011853,0.31410939){\rotatebox{90}{\makebox(0,0)[t]{\lineheight{1.25}\smash{\begin{tabular}[t]{c}Relative shift $\varepsilon_q$ [\%]\end{tabular}}}}}%
    \put(0.40985155,0.01319653){\makebox(0,0)[lt]{\lineheight{1.25}\smash{\begin{tabular}[t]{l}Time constant $\tau_q$ [s]\end{tabular}}}}%
    \put(0,0){\includegraphics[width=\unitlength,page=2]{vqa_qu.pdf}}%
    \put(0.12170882,0.05926077){\makebox(0,0)[t]{\lineheight{1.25}\smash{\begin{tabular}[t]{c}0.01\end{tabular}}}}%
    \put(0,0){\includegraphics[width=\unitlength,page=3]{vqa_qu.pdf}}%
    \put(0.29816692,0.05926077){\makebox(0,0)[t]{\lineheight{1.25}\smash{\begin{tabular}[t]{c}0.1\end{tabular}}}}%
    \put(0,0){\includegraphics[width=\unitlength,page=4]{vqa_qu.pdf}}%
    \put(0.47462499,0.05926077){\makebox(0,0)[t]{\lineheight{1.25}\smash{\begin{tabular}[t]{c}1\end{tabular}}}}%
    \put(0,0){\includegraphics[width=\unitlength,page=5]{vqa_qu.pdf}}%
    \put(0.10211109,0.1811733){\makebox(0,0)[rt]{\lineheight{1.25}\smash{\begin{tabular}[t]{r}0.1\end{tabular}}}}%
    \put(0,0){\includegraphics[width=\unitlength,page=6]{vqa_qu.pdf}}%
    \put(0.10211109,0.30783202){\makebox(0,0)[rt]{\lineheight{1.25}\smash{\begin{tabular}[t]{r}1\end{tabular}}}}%
    \put(0,0){\includegraphics[width=\unitlength,page=7]{vqa_qu.pdf}}%
    \put(0.10211109,0.4344907){\makebox(0,0)[rt]{\lineheight{1.25}\smash{\begin{tabular}[t]{r}10\end{tabular}}}}%
    \put(0,0){\includegraphics[width=\unitlength,page=8]{vqa_qu.pdf}}%
    \put(0.6473057,0.05926078){\makebox(0,0)[t]{\lineheight{1.25}\smash{\begin{tabular}[t]{c}0.01\end{tabular}}}}%
    \put(0,0){\includegraphics[width=\unitlength,page=9]{vqa_qu.pdf}}%
    \put(0.81767991,0.05926078){\makebox(0,0)[t]{\lineheight{1.25}\smash{\begin{tabular}[t]{c}0.1\end{tabular}}}}%
    \put(0,0){\includegraphics[width=\unitlength,page=10]{vqa_qu.pdf}}%
    \put(0.98805409,0.05926078){\makebox(0,0)[t]{\lineheight{1.25}\smash{\begin{tabular}[t]{c}1\end{tabular}}}}%
    \put(0,0){\includegraphics[width=\unitlength,page=11]{vqa_qu.pdf}}%
    \put(0.6298256,0.16807014){\makebox(0,0)[rt]{\lineheight{1.25}\smash{\begin{tabular}[t]{r}-0.6\end{tabular}}}}%
    \put(0,0){\includegraphics[width=\unitlength,page=12]{vqa_qu.pdf}}%
    \put(0.6298256,0.26864){\makebox(0,0)[rt]{\lineheight{1.25}\smash{\begin{tabular}[t]{r}-0.4\end{tabular}}}}%
    \put(0,0){\includegraphics[width=\unitlength,page=13]{vqa_qu.pdf}}%
    \put(0.6298256,0.3692099){\makebox(0,0)[rt]{\lineheight{1.25}\smash{\begin{tabular}[t]{r}-0.2\end{tabular}}}}%
    \put(0,0){\includegraphics[width=\unitlength,page=14]{vqa_qu.pdf}}%
    \put(0.6298256,0.46977979){\makebox(0,0)[rt]{\lineheight{1.25}\smash{\begin{tabular}[t]{r}0.0\end{tabular}}}}%
    \put(0,0){\includegraphics[width=\unitlength,page=15]{vqa_qu.pdf}}%
    \put(0.57616917,0.60528568){\makebox(0,0)[lt]{\lineheight{1.25}\smash{\begin{tabular}[t]{l}Baseline\end{tabular}}}}%
    \put(0,0){\includegraphics[width=\unitlength,page=16]{vqa_qu.pdf}}%
    \put(0.1140215,0.60877825){\makebox(0,0)[lt]{\lineheight{1.25}\smash{\begin{tabular}[t]{l}Certificate Boundary \cite{haeberle2026}\end{tabular}}}}%
    \put(0,0){\includegraphics[width=\unitlength,page=17]{vqa_qu.pdf}}%
    \put(0.79393952,0.60878767){\makebox(0,0)[lt]{\lineheight{1.25}\smash{\begin{tabular}[t]{l}$k_q = 10$\end{tabular}}}}%
    \put(0,0){\includegraphics[width=\unitlength,page=18]{vqa_qu.pdf}}%
    \put(0.07901246,0.56401143){\makebox(0,0)[lt]{\lineheight{1.25}\smash{\begin{tabular}[t]{l}$k_q = 31.42$\end{tabular}}}}%
    \put(0,0){\includegraphics[width=\unitlength,page=19]{vqa_qu.pdf}}%
    \put(0.46542242,0.56401143){\makebox(0,0)[lt]{\lineheight{1.25}\smash{\begin{tabular}[t]{l}$k_q = 100$\end{tabular}}}}%
    \put(0,0){\includegraphics[width=\unitlength,page=20]{vqa_qu.pdf}}%
    \put(0.79393952,0.56401143){\makebox(0,0)[lt]{\lineheight{1.25}\smash{\begin{tabular}[t]{l}$k_q = 314.2$\end{tabular}}}}%
    \put(0,0){\includegraphics[width=\unitlength,page=21]{vqa_qu.pdf}}%
  \end{picture}%
\endgroup%

%% file: fig/emt_study.pdf_tex
\begingroup%
  \makeatletter%
  \providecommand\color[2][]{%
    \errmessage{(Inkscape) Color is used for the text in Inkscape, but the package 'color.sty' is not loaded}%
    \renewcommand\color[2][]{}%
  }%
  \providecommand\transparent[1]{%
    \errmessage{(Inkscape) Transparency is used (non-zero) for the text in Inkscape, but the package 'transparent.sty' is not loaded}%
    \renewcommand\transparent[1]{}%
  }%
  \providecommand\rotatebox[2]{#2}%
  \newcommand*\fsize{\dimexpr\f@size pt\relax}%
  \newcommand*\lineheight[1]{\fontsize{\fsize}{#1\fsize}\selectfont}%
  \ifx\svgwidth\undefined%
    \setlength{\unitlength}{232.5330658bp}%
    \ifx\svgscale\undefined%
      \relax%
    \else%
      \setlength{\unitlength}{\unitlength * \real{\svgscale}}%
    \fi%
  \else%
    \setlength{\unitlength}{\svgwidth}%
  \fi%
  \global\let\svgwidth\undefined%
  \global\let\svgscale\undefined%
  \makeatother%
  \begin{picture}(1,0.65305772)%
    \lineheight{1}%
    \setlength\tabcolsep{0pt}%
    \put(0,0){\includegraphics[width=\unitlength,page=1]{emt_study.pdf}}%
    \put(0.09722886,0.09205898){\makebox(0,0)[rt]{\lineheight{1.25}\smash{\begin{tabular}[t]{r}0\end{tabular}}}}%
    \put(0,0){\includegraphics[width=\unitlength,page=2]{emt_study.pdf}}%
    \put(0.09722886,0.2261522){\makebox(0,0)[rt]{\lineheight{1.25}\smash{\begin{tabular}[t]{r}20\end{tabular}}}}%
    \put(0,0){\includegraphics[width=\unitlength,page=3]{emt_study.pdf}}%
    \put(0.09722886,0.36024541){\makebox(0,0)[rt]{\lineheight{1.25}\smash{\begin{tabular}[t]{r}40\end{tabular}}}}%
    \put(0,0){\includegraphics[width=\unitlength,page=4]{emt_study.pdf}}%
    \put(0.09722886,0.4943386){\makebox(0,0)[rt]{\lineheight{1.25}\smash{\begin{tabular}[t]{r}60\end{tabular}}}}%
    \put(0.03252016,0.18776246){\rotatebox{90}{\makebox(0,0)[lt]{\lineheight{1.25}\smash{\begin{tabular}[t]{l}Boundary $d_p \mathrm{[\frac{rad}{s}]}$\end{tabular}}}}}%
    \put(0,0){\includegraphics[width=\unitlength,page=5]{emt_study.pdf}}%
    \put(0.1161509,0.0586771){\makebox(0,0)[t]{\lineheight{1.25}\smash{\begin{tabular}[t]{c}0.1\end{tabular}}}}%
    \put(0,0){\includegraphics[width=\unitlength,page=6]{emt_study.pdf}}%
    \put(0.2733363,0.0586771){\makebox(0,0)[t]{\lineheight{1.25}\smash{\begin{tabular}[t]{c}0.5\end{tabular}}}}%
    \put(0,0){\includegraphics[width=\unitlength,page=7]{emt_study.pdf}}%
    \put(0.46981803,0.0586771){\makebox(0,0)[t]{\lineheight{1.25}\smash{\begin{tabular}[t]{c}1\end{tabular}}}}%
    \put(0,0){\includegraphics[width=\unitlength,page=8]{emt_study.pdf}}%
    \put(0.63438694,0.05867711){\makebox(0,0)[t]{\lineheight{1.25}\smash{\begin{tabular}[t]{c}0.1\end{tabular}}}}%
    \put(0,0){\includegraphics[width=\unitlength,page=9]{emt_study.pdf}}%
    \put(0.79157234,0.05867711){\makebox(0,0)[t]{\lineheight{1.25}\smash{\begin{tabular}[t]{c}0.5\end{tabular}}}}%
    \put(0,0){\includegraphics[width=\unitlength,page=10]{emt_study.pdf}}%
    \put(0.98805407,0.05867711){\makebox(0,0)[t]{\lineheight{1.25}\smash{\begin{tabular}[t]{c}1\end{tabular}}}}%
    \put(0,0){\includegraphics[width=\unitlength,page=11]{emt_study.pdf}}%
    \put(0.6154649,0.14234395){\makebox(0,0)[rt]{\lineheight{1.25}\smash{\begin{tabular}[t]{r}-20\end{tabular}}}}%
    \put(0,0){\includegraphics[width=\unitlength,page=12]{emt_study.pdf}}%
    \put(0.6154649,0.26805633){\makebox(0,0)[rt]{\lineheight{1.25}\smash{\begin{tabular}[t]{r}-10\end{tabular}}}}%
    \put(0,0){\includegraphics[width=\unitlength,page=13]{emt_study.pdf}}%
    \put(0.6154649,0.39376871){\makebox(0,0)[rt]{\lineheight{1.25}\smash{\begin{tabular}[t]{r}0\end{tabular}}}}%
    \put(0.54300241,0.31410937){\rotatebox{90}{\makebox(0,0)[t]{\lineheight{1.25}\smash{\begin{tabular}[t]{c}Relative shift $\varepsilon_p$ [\%]\end{tabular}}}}}%
    \put(0,0){\includegraphics[width=\unitlength,page=14]{emt_study.pdf}}%
    \put(0.40985154,0.01319648){\makebox(0,0)[lt]{\lineheight{1.25}\smash{\begin{tabular}[t]{l}Time constant $\tau_p$ [s]\end{tabular}}}}%
    \put(0,0){\includegraphics[width=\unitlength,page=15]{emt_study.pdf}}%
    \put(0.57616917,0.60528568){\makebox(0,0)[lt]{\lineheight{1.25}\smash{\begin{tabular}[t]{l}Baseline\end{tabular}}}}%
    \put(0,0){\includegraphics[width=\unitlength,page=16]{emt_study.pdf}}%
    \put(0.1140215,0.60877825){\makebox(0,0)[lt]{\lineheight{1.25}\smash{\begin{tabular}[t]{l}Certificate Boundary \cite{haeberle2026}\end{tabular}}}}%
    \put(0,0){\includegraphics[width=\unitlength,page=17]{emt_study.pdf}}%
    \put(0.79393952,0.60878767){\makebox(0,0)[lt]{\lineheight{1.25}\smash{\begin{tabular}[t]{l}$k_p = 10$\end{tabular}}}}%
    \put(0,0){\includegraphics[width=\unitlength,page=18]{emt_study.pdf}}%
    \put(0.07901246,0.56401143){\makebox(0,0)[lt]{\lineheight{1.25}\smash{\begin{tabular}[t]{l}$k_p = 31.42$\end{tabular}}}}%
    \put(0,0){\includegraphics[width=\unitlength,page=19]{emt_study.pdf}}%
    \put(0.46542242,0.56401143){\makebox(0,0)[lt]{\lineheight{1.25}\smash{\begin{tabular}[t]{l}$k_p = 100$\end{tabular}}}}%
    \put(0,0){\includegraphics[width=\unitlength,page=20]{emt_study.pdf}}%
    \put(0.79393952,0.56401143){\makebox(0,0)[lt]{\lineheight{1.25}\smash{\begin{tabular}[t]{l}$k_p = 314.2$\end{tabular}}}}%
    \put(0,0){\includegraphics[width=\unitlength,page=21]{emt_study.pdf}}%
  \end{picture}%
\endgroup%

%% file: fig/EMT_raw.pdf_tex
\begingroup%
  \makeatletter%
  \providecommand\color[2][]{%
    \errmessage{(Inkscape) Color is used for the text in Inkscape, but the package 'color.sty' is not loaded}%
    \renewcommand\color[2][]{}%
  }%
  \providecommand\transparent[1]{%
    \errmessage{(Inkscape) Transparency is used (non-zero) for the text in Inkscape, but the package 'transparent.sty' is not loaded}%
    \renewcommand\transparent[1]{}%
  }%
  \providecommand\rotatebox[2]{#2}%
  \newcommand*\fsize{\dimexpr\f@size pt\relax}%
  \newcommand*\lineheight[1]{\fontsize{\fsize}{#1\fsize}\selectfont}%
  \ifx\svgwidth\undefined%
    \setlength{\unitlength}{251.05851746bp}%
    \ifx\svgscale\undefined%
      \relax%
    \else%
      \setlength{\unitlength}{\unitlength * \real{\svgscale}}%
    \fi%
  \else%
    \setlength{\unitlength}{\svgwidth}%
  \fi%
  \global\let\svgwidth\undefined%
  \global\let\svgscale\undefined%
  \makeatother%
  \begin{picture}(1,0.54195727)%
    \lineheight{1}%
    \setlength\tabcolsep{0pt}%
    \put(0,0){\includegraphics[width=\unitlength,page=1]{EMT_raw.pdf}}%
    \put(0.1353742,0.08617207){\makebox(0,0)[t]{\lineheight{1.25}\smash{\begin{tabular}[t]{c}0\end{tabular}}}}%
    \put(0,0){\includegraphics[width=\unitlength,page=2]{EMT_raw.pdf}}%
    \put(0.2471308,0.08617207){\makebox(0,0)[t]{\lineheight{1.25}\smash{\begin{tabular}[t]{c}100\end{tabular}}}}%
    \put(0,0){\includegraphics[width=\unitlength,page=3]{EMT_raw.pdf}}%
    \put(0.3588874,0.08617207){\makebox(0,0)[t]{\lineheight{1.25}\smash{\begin{tabular}[t]{c}200\end{tabular}}}}%
    \put(0,0){\includegraphics[width=\unitlength,page=4]{EMT_raw.pdf}}%
    \put(0.47064401,0.08617207){\makebox(0,0)[t]{\lineheight{1.25}\smash{\begin{tabular}[t]{c}300\end{tabular}}}}%
    \put(0,0){\includegraphics[width=\unitlength,page=5]{EMT_raw.pdf}}%
    \put(0.10826601,0.11315155){\makebox(0,0)[rt]{\lineheight{1.25}\smash{\begin{tabular}[t]{r}-1\end{tabular}}}}%
    \put(0,0){\includegraphics[width=\unitlength,page=6]{EMT_raw.pdf}}%
    \put(0.10826601,0.192187){\makebox(0,0)[rt]{\lineheight{1.25}\smash{\begin{tabular}[t]{r}-0.5\end{tabular}}}}%
    \put(0,0){\includegraphics[width=\unitlength,page=7]{EMT_raw.pdf}}%
    \put(0.10826601,0.27122241){\makebox(0,0)[rt]{\lineheight{1.25}\smash{\begin{tabular}[t]{r}0\end{tabular}}}}%
    \put(0,0){\includegraphics[width=\unitlength,page=8]{EMT_raw.pdf}}%
    \put(0.10826601,0.35025786){\makebox(0,0)[rt]{\lineheight{1.25}\smash{\begin{tabular}[t]{r}0.5\end{tabular}}}}%
    \put(0,0){\includegraphics[width=\unitlength,page=9]{EMT_raw.pdf}}%
    \put(0.10826601,0.4292933){\makebox(0,0)[rt]{\lineheight{1.25}\smash{\begin{tabular}[t]{r}1\end{tabular}}}}%
    \put(0.04200116,0.21059529){\rotatebox{90}{\makebox(0,0)[lt]{\lineheight{1.25}\smash{\begin{tabular}[t]{l}$\Delta f$ [Hz]\end{tabular}}}}}%
    \put(0,0){\includegraphics[width=\unitlength,page=10]{EMT_raw.pdf}}%
    \put(0.63424516,0.08617207){\makebox(0,0)[t]{\lineheight{1.25}\smash{\begin{tabular}[t]{c}0\end{tabular}}}}%
    \put(0,0){\includegraphics[width=\unitlength,page=11]{EMT_raw.pdf}}%
    \put(0.74600178,0.08617207){\makebox(0,0)[t]{\lineheight{1.25}\smash{\begin{tabular}[t]{c}100\end{tabular}}}}%
    \put(0,0){\includegraphics[width=\unitlength,page=12]{EMT_raw.pdf}}%
    \put(0.85775833,0.08617207){\makebox(0,0)[t]{\lineheight{1.25}\smash{\begin{tabular}[t]{c}200\end{tabular}}}}%
    \put(0,0){\includegraphics[width=\unitlength,page=13]{EMT_raw.pdf}}%
    \put(0.96951494,0.08617207){\makebox(0,0)[t]{\lineheight{1.25}\smash{\begin{tabular}[t]{c}300\end{tabular}}}}%
    \put(0,0){\includegraphics[width=\unitlength,page=14]{EMT_raw.pdf}}%
    \put(0.60713698,0.11315155){\makebox(0,0)[rt]{\lineheight{1.25}\smash{\begin{tabular}[t]{r}0.9\end{tabular}}}}%
    \put(0,0){\includegraphics[width=\unitlength,page=15]{EMT_raw.pdf}}%
    \put(0.60713698,0.27122241){\makebox(0,0)[rt]{\lineheight{1.25}\smash{\begin{tabular}[t]{r}1.0\end{tabular}}}}%
    \put(0,0){\includegraphics[width=\unitlength,page=16]{EMT_raw.pdf}}%
    \put(0.60713698,0.4292933){\makebox(0,0)[rt]{\lineheight{1.25}\smash{\begin{tabular}[t]{r}1.1\end{tabular}}}}%
    \put(0.53355809,0.22985123){\rotatebox{90}{\makebox(0,0)[lt]{\lineheight{1.25}\smash{\begin{tabular}[t]{l}$v$ [p.u.]\end{tabular}}}}}%
    \put(0,0){\includegraphics[width=\unitlength,page=17]{EMT_raw.pdf}}%
    \put(0.54000005,0.02351494){\makebox(0,0)[t]{\lineheight{1.25}\smash{\begin{tabular}[t]{c}Time since disturbance [s]\end{tabular}}}}%
    \put(0,0){\includegraphics[width=\unitlength,page=18]{EMT_raw.pdf}}%
    \put(0.08091621,0.48882234){\makebox(0,0)[lt]{\lineheight{1.25}\smash{\begin{tabular}[t]{l}Baseline\end{tabular}}}}%
    \put(0,0){\includegraphics[width=\unitlength,page=19]{EMT_raw.pdf}}%
    \put(0.3081007,0.49197001){\makebox(0,0)[lt]{\lineheight{1.25}\smash{\begin{tabular}[t]{l}$k_p = 10$\end{tabular}}}}%
    \put(0,0){\includegraphics[width=\unitlength,page=20]{EMT_raw.pdf}}%
    \put(0.54186608,0.49197001){\makebox(0,0)[lt]{\lineheight{1.25}\smash{\begin{tabular}[t]{l}$k_p = 100$\end{tabular}}}}%
    \put(0,0){\includegraphics[width=\unitlength,page=21]{EMT_raw.pdf}}%
    \put(0.79236184,0.49197001){\makebox(0,0)[lt]{\lineheight{1.25}\smash{\begin{tabular}[t]{l}$k_p = 314.2$\end{tabular}}}}%
    \put(0,0){\includegraphics[width=\unitlength,page=22]{EMT_raw.pdf}}%
  \end{picture}%
\endgroup%